\documentclass[10pt,journal,compsoc]{IEEEtran}

\usepackage{iftex}
\ifXeTeX
  \usepackage{fontspec}
\fi
\usepackage{amsmath}
\usepackage{amssymb}
\usepackage{array}
\usepackage{booktabs}
\usepackage{graphicx}
\usepackage{siunitx}
\usepackage{xspace}
\usepackage{xurl}
\usepackage[hidelinks]{hyperref}
\newcommand{\Mdated}{M\textsubscript{dated}\xspace}
\newcommand{\Msnap}{M\textsubscript{oracle}\xspace}
\newcommand{\Mterm}{M\textsubscript{terminal}\xspace}
\newcommand{\Rdated}{R\textsubscript{dated}\xspace}
\newcommand{\Rsnap}{R\textsubscript{snapshot}\xspace}

\AtBeginDocument{\setlength{\parfillskip}{0pt plus 0.75\columnwidth}}
\begin{document}

\title{What Was Known That Day: Point-in-Time Evaluation of Vulnerability Matching and Prioritisation}

\author{Yuning~Jiang,~Xinzhe~Chen,~and~Jianguo~Ding\IEEEcompsocitemizethanks{\IEEEcompsocthanksitem Y. Jiang is an Independent Researcher.\protect\\ E-mail: yuning.jiang17@gmail.com.\IEEEcompsocthanksitem X. Chen is with the National University of Singapore, Singapore.\protect\\ E-mail: chenxinzhe132@gmail.com.\IEEEcompsocthanksitem J. Ding is with the Department of Computer Science, Blekinge Institute of Technology, 371 79 Karlskrona, Sweden.\protect\\ E-mail: jianguo.ding@bth.se.}}

\IEEEtitleabstractindextext{\begin{abstract}
Vulnerability management tools and their evaluations read today's CVE data, whereas defenders act on what was public on the decision day.
We reconstruct daily public states for 397,612 CVEs from April 2021 to October 2026 across affected products, scores, KEV listings and exploitation evidence, marking unrecoverable states unknown.
On publication day, the CVE record already named an affected product for over 93\% of 2024--2025 KEV CVEs versus 2.5\% in NVD, whereas EPSS scores rose mainly after CISA listed them.
Replaying matching and ranking under a shared remediation budget across 200 synthetic inventories exposes a +19.0-point interaction between late products and late scores: snapshot scores exaggerate the value of oracle matching, while under day-of scores matching changes \emph{which} CVEs receive timely fixes as well as how many (703 versus 1,041 covered pairs, with 626 shared).
Joint snapshot overstatement is policy-dependent, reaching a median of 52.4 percentage points for an EPSS-based rule and 11.0 for CVSS alone, and persists after an LLM-assisted product audit.
A language model recovers an eventual NVD product on publication day for 68.6\% of NVD-labelled KEV CVEs, yet budget and ranking bottlenecks prevent any detectable coverage gain (95\% intervals exclude gains above 3.1 percentage points).
We document the reconstruction, its per-CVE outputs and a frozen prospective baseline protocol.
\end{abstract}

}

\maketitle
\IEEEdisplaynontitleabstractindextext
\IEEEpeerreviewmaketitle
\bstctlcite{IEEEexample:BSTcontrol}

\section{Introduction}\label{sec:intro}

\begin{figure}[t]
\centering
\includegraphics[width=\columnwidth]{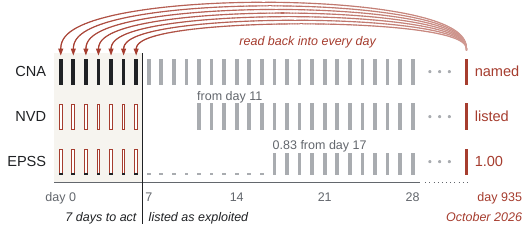}
\caption{What was public about one exploited CVE (CVE-2024-3273), one stroke per day. A stroke means that the CNA record or NVD named an affected product; for EPSS, its height is the score, with a visible minimum. Strokes are black before CISA listed the CVE as exploited and grey from then on. An evaluation that reads the October 2026 snapshot (solid red) assumes that its values already held in the first seven days (outlines), when NVD named no product and EPSS was near zero. EPSS typically rises the day after listing (Figure~\ref{fig:epss-listing}).}
\label{fig:timeline}
\end{figure}

\IEEEPARstart{W}{hen} a CVE is published, a defender has to decide with what is public that day whether it affects anything they run and whether it is among the few they can fix now.
Scanners, SBOM tools and prioritisation services answer both questions from the same public sources: the products NVD lists for a CVE, its CVSS and CWE, and its EPSS score.
So do the studies that evaluate them, but usually with the data as it stands when the study is run, months or years after the decision~\cite{waereus2020cpe,alfasi2024vulnscopper,shimizu2026chaining,koscinski2025conflicting,iannone2024early}.
That such fields are often missing at first has been measured~\cite{albedah2026metadata,suciu2022expected}, and point-in-time studies of EPSS have shown that late scores flatter it~\cite{martinuz2026ties,paul2026epss}.
Two public artefacts rebuild past CVE data, but one record per CVE at a single date, without NVD's product configurations or the CPE dictionary~\cite{bakare2026pointintime,paul2026epss}.
What has been missing is a reconstruction that covers product data and scores together, day by day, and that separates a field that was absent on a day from one whose state on that day can no longer be recovered.
Figure~\ref{fig:timeline} shows the gap for one exploited CVE.

We build that reconstruction for the 2,022 UTC days from 14 April 2021 to 26 October 2026 (\S\ref{sec:data}).
For each day it holds what was public about 397,612 CVEs: NVD product configurations, the CNA and ADP records of the CVE List, the CPE dictionary, CVSS from every scorer, CWE, the daily EPSS file with its model version, KEV listing dates and dated public reports of exploitation.
States hidden behind an NVD change that cannot be undone, or before a record's first archived version, are marked unknown.
Readers return only what was public on the requested day and refuse later days.

The reconstruction first exposes a timing gap at publication and tests whether automated product recovery closes it.
For over 93\% of 2024--2025 CVEs later added to CISA's Known Exploited Vulnerabilities (KEV) catalogue, the CNA record already named an affected product on publication day, whereas NVD listed configurations for only 2.5\% and took a median of 8--9 days (often after KEV listing; \S\ref{sec:data}).
Mapping those CNA records against the contemporaneous CPE dictionary with a language model recovers an eventual NVD product on publication day for 68.6\% of NVD-labelled KEV CVEs, ahead of heuristic rules at 58.8\% (\S\ref{sec:recovery}).
Yet under a fixed remediation budget, ranking and capacity absorb most of these extra matches, leaving no detectable gain in coverage before KEV listing (\S\ref{sec:chain-llm}).

Our 1,030-day decision-chain replay explains why, revealing two effects missed by score-only evaluations.
First, snapshot scores inflate the apparent value of oracle matching through a median interaction of +19.0 percentage points (positive in 196 of 200 inventories); in a separate fixed-matcher comparison (\S\ref{sec:chain-results}, Table~\ref{tab:chain-executable}), final product fields add only 3.1 points [0.0, 6.5] with day-of scores versus 21.8 with snapshot scores.
Second, dated matching alters \emph{which} CVEs receive timely fixes as well as how many, with dated and oracle matching covering 703 and 1,041 CVE--inventory pairs and sharing 626 (\S\ref{sec:chain-executable}).
Because EPSS scores of exploited CVEs rise around KEV listing (from a median of 0.002 the day before listing to 0.15 a week later), evaluations reading later snapshots overstate coverage before listing in a policy-dependent way. The median overstatement is 52.4 percentage points for an EPSS-based policy (9.8\% versus 64.7\%) and 11.0 for CVSS alone, or 51.1 and 10.0 after an LLM-assisted product audit (\S\ref{sec:chain-scores}, \S\ref{sec:truth-audit}).

Finally, policy comparisons are sensitive to how evaluations are framed.
With dated inputs, CVSS leads the EPSS-based policy across per-inventory replays yet trails in a whole-catalogue queue, and prior published evaluations shift substantially with decision dates, label clocks and input availability (\S\ref{sec:chain-design-conflict}, \S\ref{sec:published}).
Throughout, the replay holds historical exploitation fixed rather than modelling attacker adaptation~\cite{jiang2026replaymisranks}.

We make three contributions.
\begin{itemize}
\item We reconstruct daily CVE, product, score and exploitation data, marking unrecoverable states as unknown. The artefact includes code, readers, input checksums, task briefs and cited per-CVE outputs (\S\ref{sec:data}, \S\ref{sec:discussion}).
\item We replay matching and ranking under one budget to measure how product and score timing interact, which CVEs receive timely fixes and how early model matches affect coverage (\S\ref{sec:data}, \S\ref{sec:recovery}, \S\ref{sec:chain}).
\item We audit KEV products with one human reviewer and two models, re-examine prior evaluations and provide a frozen prospective protocol for whole-catalogue rankings and a checklist for retrospective studies (\S\ref{sec:truth}, \S\ref{sec:published}, \S\ref{sec:prospective}, \S\ref{sec:discussion}).
\end{itemize}

\section{Background and Related Work}\label{sec:background}

\subsection{Where vulnerability data come from}
A CVE record is published by a CVE Numbering Authority (CNA) in the CVE JSON 5 format, through the public \texttt{cvelistV5} repository~\cite{cve2025recordformat,cve2026cvelistv5}.
The CNA names the affected vendor and product in free text, and Authorized Data Publishers (ADPs) such as CISA may add to the record~\cite{cisa2026vulnrichment}.
NVD then enriches the record with CVSS scores, CWE identifiers and product configurations expressed in the CPE naming scheme, against a dictionary of CPE names that grows as new products appear~\cite{nvd2026cpefeed,nvd2026cpeapi}.
Since 15 April 2026, NIST enriches with priority CVEs in KEV, in software used by the federal government and in software designated critical, and has marked its earlier backlog as not scheduled~\cite{nist2026nvdoperations,nvd2026vulnstatus}.
EPSS publishes a daily probability that each CVE will see exploitation activity in the next 30 days~\cite{jacobs2021epss,jacobs2023enhancing,first2026epssdata}, and CISA's Known Exploited Vulnerabilities (KEV) catalogue lists CVEs with evidence of exploitation, with the date each was added~\cite{cisa2026kev}.
SSVC~\cite{spring2021ssvc} and the LEV metric~\cite{mell2025lev} build decisions on top of these sources, and empirical vulnerability studies use KEV and other public exploitation records as outcomes~\cite{iannone2024early,koscinski2025conflicting,bonhomme2026exploited}.

\subsection{Timing and quality of the data}
The delay before NVD scores a CVE has long been documented: Ruohonen measured it for CVSS~\cite{ruohonen2019look}, and Suciu et al.\ found CVSS scores for only 9\% of vulnerabilities at disclosure~\cite{suciu2022expected}.
Other work shows NVD records to be inconsistent with vendor reports~\cite{dong2019towards} and of uneven quality~\cite{anwar2022cleaning}.
Most directly, Albedah et al.\ measure from NVD's change history how often metadata are absent at the time a prediction is needed~\cite{albedah2026metadata}.
Bonhomme and Dulaunoy compute intervals between exploitation, patch and disclosure from open, machine-readable evidence~\cite{bonhomme2026exploited}.
They measure from a single snapshot of that evidence, taken on 3 November 2026, rather than from what each source showed on earlier days, and they report that one collector had recorded published exploit code as exploitation (\S\ref{sec:data}).
These studies measure availability and timing.
We measure what the missing data do to decisions under a budget, and we include the CNA record and the CPE dictionary, which those studies do not reconstruct by date.

\subsection{Look-ahead in evaluating prioritisation}
Allodi and Massacci showed with case-control studies that a high CVSS score alone is a weak marker of exploitation~\cite{allodi2014comparing}.
Evaluating a model with information from after the prediction time is a known pitfall in security machine learning, called temporal snooping by Arp et al.~\cite{arp2022dos}.
Pendlebury et al.\ showed for malware classifiers how much splits that ignore time inflate results~\cite{pendlebury2019tesseract}.
For exploit prediction, Bullough et al.\ showed that random train–test splits let future information leak into the model~\cite{bullough2017predicting}, and Iannone et al.\ noted that many studies use CVE records with all later updates, including those made after exploitation~\cite{iannone2024early}.
Shimizu and Hashimoto evaluate prioritisation with a single snapshot of scores taken at study time~\cite{shimizu2026chaining}.
Koscinski et al.\ compare scoring systems on Microsoft Patch Tuesday CVEs with the EPSS file of a single date, and separately analyse KEV CVEs with their EPSS history before listing~\cite{koscinski2025conflicting}.
Others take care to use scores as they stood: EPSS v3 was tested on features as of a fixed past date~\cite{jacobs2023enhancing}, LEV is computed from every daily EPSS file~\cite{mell2025lev}, and Parla uses EPSS history before a CVE's KEV listing~\cite{parla2024efficacy}.
Closest to our ranking analysis, Martinuz and Ceravolo compare CVSS and EPSS as of 30 days after publication at a fixed budget~\cite{martinuz2026ties}, Paul re-evaluates EPSS over five years with point-in-time scores~\cite{paul2026epss}, and Alpay and Alpay show an eight-fold inflation of recall when evidence is not filtered by decision time~\cite{alpay2026compute}.
ThreatLens ranks CVEs from weekly evidence snapshots with forward-in-time splits; its authors note that they do not reconstruct historical NVD revisions and that the ranking is not specific to an organisation's assets~\cite{motamedisedeh2026threatlens}.
Two public artefacts rebuild past vulnerability data for such evaluations.
Bakare takes, for each of 86,175 CVEs with a first EPSS score between March 2023 and July 2025, the CNA container of its CVE List record at the end of that day, together with that day's EPSS score, and labels whether KEV lists it within 365 days~\cite{bakare2026pointintime}.
Its product data are the CNA's vendor and product strings on that one day; a record it cannot read is flagged, but a field missing from a record is left empty, so an absent field and an unrecoverable one look the same.
Paul evaluates EPSS as of 30 days after publication for CVEs of 2021 to 2025, with CVSS taken from NVD's current records~\cite{paul2026epss}.
Neither follows a field from day to day, reads the ADP containers, or rebuilds NVD's product configurations or the CPE dictionary; our reconstruction does all of these and marks each state it cannot recover.
PITVuln archives the daily EPSS files and, from October 2026, daily snapshots of the CVE List and KEV, and reports that ranking past CVEs with today's EPSS scores raises the area under the curve for KEV listing within 30 days from 0.63 to 0.94~\cite{mandal2026pitvuln}; it does not replay the CVE List history or rebuild NVD's product configurations.
Gordeychik simulates capacity-bounded patch queues over the 245 CVEs added to KEV in 2025 and reports the share patched by the listing date under thresholds on dated evidence~\cite{gordeychik2026ups}, the closest design to our replay; it does not match CVEs to an inventory's products.
Prior work has thus evaluated dated rankings and evidence-based queue admission under capacity constraints.
We additionally reconstruct which products could be matched to each inventory on each day and measure how that timing interacts with the score date under a shared budget.

\subsection{Matching CVEs to products}
Methods that predict affected products from a CVE's text are usually evaluated against NVD's final CPE configurations, with random splits~\cite{waereus2020cpe,hu2024cpeidentifier,alfasi2024vulnscopper}.
Shi et al.\ build a knowledge graph from an explicit snapshot and predict the CPE links NVD added later~\cite{shi2024threatkg}, the closest design to ours, but they predict from the graph rather than from what the CNA published.
For third-party libraries, Lyu et al.\ show that F1 falls from about 0.7 to 0.24 once the evaluation respects chronology~\cite{lyu2023chronos}, and Chen et al.\ move from a random split~\cite{chen2020libraries} to a chronological one when generating affected package names with a language model~\cite{chen2024vullibgen}.
A separate line maps an organisation's software inventory to CPE names~\cite{sanguino2017cpe,huff2021recommender}.
VulCPE~\cite{jiang2025vulcpe} retrieves vulnerabilities for a product from extracted entities, and VulRG~\cite{jiang2025vulrg} ranks patches over an attack and dependency graph; we examine which of VulRG's inputs exist on the decision day in \S\ref{sec:published}.
None of these studies asks which products were matchable on the day a defender had to decide, or what late product data cost under a given ranking.

\section{Point-in-Time Reconstruction}\label{sec:data}

We rebuild, for each of the 2,022 UTC days from 14 April 2021 to 26 October 2026, the state of every public field a defender could have used that day.
A CVE's publication day is the UTC day of the publication date in its NVD record, and every state is read at the close of a UTC day.
The catalogue holds the 397,612 CVEs published by the end of that window, including 152,027 published before it; 244,134 were published within the window and never rejected.
Days from 28 October 2026 onward remain unread (with 28 October to 21 November 2026 held out as a temporal check gap before the 22 November freeze and 23 November onward as the prospective cohort; \S\ref{sec:prospective}); the code refuses to read them.

\subsection{Sources}
\paragraph{NVD}
NVD publishes a change history for each CVE, but the event that records a CVE's first receipt exists only from late 2023.
We therefore start from the NVD snapshot of 27 October 2026 and undo each recorded change, newest first, to recover CVSS vectors, descriptions, CWE identifiers and product configurations on every earlier day.
Each undo is checked: the configuration it removes must equal the one the event says it added.
When a check fails, every day strictly before the failing event is marked unknown rather than guessed.
This affects 23,768 events across 9,481 CVEs; a sensitivity analysis drops these CVEs (\S\ref{sec:chain-sensitivity}).

\paragraph{CVE records}
The CNA's affected-product entries, and those of ADP containers such as CISA's, come from the full git history of the CVE List V5 repository, bounded at a commit of 27 October 2026, 02:20 UTC (80,347 commits).
Daily states stop at the close of 26 October; the bound commit and the NVD snapshot of 27 October serve as the terminal states that the reconstruction is checked against.
We take a commit's UTC day as the day its content became public.
For CVEs published from 2024 onward the first record version was committed within seven days of publication for over 99.9\% of the catalogue.
Records that entered the repository by bulk import more than seven days after publication, as did nearly all CVEs published before 2023, are unknown before their first commit, not backdated.

\paragraph{CPE dictionary}
The NVD CPE dictionary gives each entry a creation date, so a matcher on day $d$ uses only entries created by $d$.
Deprecations are not dated, so deprecated entries stay usable; this favours the dated matchers.

\paragraph{Scores and labels}
EPSS is read from FIRST's daily files.
A CVE absent from an existing day's file has no score that day; on the nine days with no upstream file, the previous file is used.
Scores are taken from whichever EPSS model was current on the day.
KEV listing dates come from the CISA catalogue.

\paragraph{Exploitation evidence}
Where we date the earliest evidence of exploitation among the selected sources (\S\ref{sec:published}, \S\ref{sec:discussion}), we take the earliest of five dated sources: the KEV listing; the first commit in which CISA's ADP container marks exploitation as active~\cite{cisa2026vulnrichment}; the first revision of a Microsoft advisory that states ``Exploited: Yes''~\cite{msrc2026api}; the patch date in Project Zero's list of zero-days exploited in the wild~\cite{projectzero2026itw}; and the exploitation entries of the inthewild catalogue~\cite{inthewild2026db}, without the entries it copies from CISA.
Project Zero's patch date is not necessarily the day exploitation was publicly confirmed.
Public exploit code is not evidence of exploitation and is not counted: mixing the two moved 40\% of the exploitation dates in a first measurement of a recent timeline study~\cite{bonhomme2026exploited}, whereas one of the 1,834 inthewild entries we use links to a code-hosting or exploit site, and that page describes the vulnerability rather than exploiting it.

\subsection{What was visible on the decision day}

\begin{table}[t]
\centering
\caption{Share (\%) of later KEV-listed CVEs with product data or a specific CWE visible on the publication day and on the KEV listing day, by publication year. Values are exact census percentages over all KEV-listed CVEs published in each year rather than sample estimates, including CVEs listed on or before publication; unknown states count in the denominator (Appendix~\ref{app:extra}). For a CVE listed before its publication, the listing-day state precedes the public record, so a listing-day share can be below the publication-day share.}
\label{tab:availability}
\small\setlength{\tabcolsep}{3pt}
\begin{tabular}{lrrrrrr}
\toprule
 & \multicolumn{2}{c}{NVD config.} & \multicolumn{2}{c}{CNA/ADP} & \multicolumn{2}{c}{Specific CWE} \\
Year ($n$) & Pub. & List. & Pub. & List. & Pub. & List. \\
\midrule
2023 (166) & 1.8 & 46.4 & 67.5 & 71.1 & 12.7 & 39.2 \\
2024 (160) & 2.5 & 38.1 & 93.1 & 93.1 & 55.0 & 73.1 \\
2025 (197) & 2.5 & 31.5 & 93.9 & 91.4 & 72.1 & 84.3 \\
2026 (197) & 12.2 & 64.0 & 99.5 & 98.0 & 77.2 & 83.2 \\
\bottomrule
\end{tabular}
\end{table}

\begin{figure}[t]
\centering
\includegraphics[width=\columnwidth]{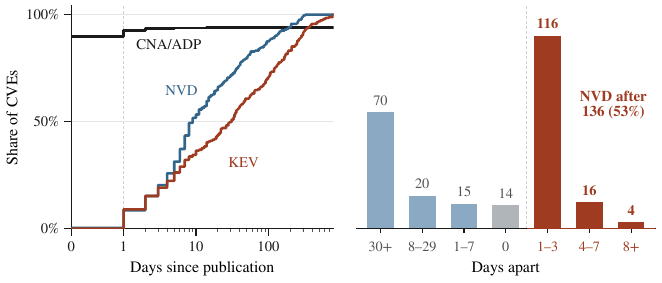}
\caption{The 255 CVEs published in 2024--2025 and listed in KEV after publication. Left: cumulative share by days since publication at which the CNA/ADP record names an affected product, NVD lists a vulnerable product, and CISA lists the CVE in KEV; the axis is linear from 0 to 1 day and logarithmic above, and the CNA/ADP curve ends at 240 of 255. Right: for each CVE, the days between NVD's first vulnerable product and the KEV listing. NVD came first for 105 CVEs (blue), on the listing day for 14 (grey), and after it for 136 (red).}
\label{fig:day0-gap}
\end{figure}

Table~\ref{tab:availability} shows the gap the rest of the paper measures.
On the publication day, NVD had product configurations for 2.5\% of the 2024 and 2025 CVEs that CISA later listed as exploited, and even on the listing day for only about a third of them.
The CNA/ADP record, by contrast, named affected products on the publication day for over 93\% of them.
Product data were therefore usually present, but not in the form that matching tools and evaluations consume.
Of these 357 CVEs, 75 were listed on their publication day and 14 before it; of the 268 listed afterwards, 13 have an unknown product state on the publication day, which leaves the 255 CVEs of Figure~\ref{fig:day0-gap}.
The 2.5\% counts only states known to be visible: 25 of the 357 have an unknown NVD configuration state that day, and counting them all as visible gives 9.5\%.

To measure how late NVD's products arrive, we take the KEV-listed CVEs that CISA listed strictly after publication and whose NVD and CNA/ADP product states are both known on the publication day: 116, 139 and 138 CVEs published in 2024, 2025 and 2026.
NVD first named a vendor and product for them a median of 9, 8 and 5 days after publication, and a quarter waited at least 33, 38.5 and 9.75 days.
For 57 (49\%), 79 (57\%) and 30 (22\%) of them, NVD named its first product only after CISA had listed the CVE as exploited.
Every one of these CVEs had an NVD product by the end of the window, and no unknown stretch hides a first naming day.
Some CVEs are listed on their publication day: of 33, 42 and 53 such CVEs, NVD named a product on the listing day for 2, 2 and 18.
Figure~\ref{fig:day0-gap} shows when product data and KEV listings appear for the 2024--2025 lag cohort.

A specific CWE, one the CWE catalogue allows for mapping, was visible on the publication day for 55.0\% and 72.1\% of the 2024 and 2025 CVEs, nearly always from the CNA (Appendix~\ref{app:extra}).
Some states cannot be recovered. The CNA/ADP products of CVEs published in 2021 and 2022 are unknown because their records entered the CVE List repository by bulk import, and the publication-day NVD configuration is unknown for 0.5\% to 4.1\% of each year's CVEs (Table~\ref{tab:unknown}).

\subsection{Validation and release}
Four checks test the reconstruction against its sources.
Replaying NVD's configuration history forward from each CVE's origin, independently of the backward undo, gives the same configuration on 96.5\% to 99.9\% of the comparable event days in each publication year; a day the undo could not certify is marked unknown and never counted as agreement.
Separate implementations that share no parser or reconstruction code with the primary one reread the raw archives for one month of CNA/ADP records (33,379 comparisons) and for all NVD product data of 2024, and every comparison agrees.
At the end of the window the reconstruction matches the pinned CVE List archive for all 414,861 records.
A seeded sample through the public reader finds no mismatch in 1,000 EPSS cells and 2,000 KEV memberships, and the reader refuses days outside its window and CVEs not yet published.
These checks test our reconstruction of the public history, not the history itself: if NVD's change log omitted an edit, no public source would show it.
The release pins every file by SHA-256, and its chain and the reproduction entry points are listed in Appendix~\ref{app:reproduction}.

\section{What Publication-Day Data Can Recover}\label{sec:recovery}

Section~\ref{sec:data} showed that on the publication day NVD rarely says which products a CVE affects, while the CNA record and its description usually do, in free text or in names that do not match the CPE dictionary.
This section asks how much of the matching gap that text can close, and why the rest stays open.
Every method here sees only what was public on the publication day.
We score it against final NVD triples, so a CVE without any final vulnerable triple is left out of scoring rather than counted as wrong.

\subsection{Methods}
We compare two rule matchers with a language model that selects among retrieved candidates.
\emph{CNA-normalised} maps the vendor and product names of the CNA/ADP record to dictionary triples after normalisation, at the 0.85 similarity threshold of the replay.
\emph{Description candidates} adds vendor-prefix, qualifier and firmware rules and name aliases learned from earlier CVEs, and falls back to product phrases extracted from the description when the record names no usable product.
These rules came out of an error analysis that included later years, so their scores are optimistic for a held-out test.

For the model, a lexical retriever first proposes the 20 dictionary triples, among those created by the publication day, that best match the record's names and description.
A local model, Qwen3.8-27B~\cite{qwen2026qwen38}, then reads the record with CVE identifiers removed and the numbered candidates, and returns the candidates it judges affected, or none, quoting its evidence verbatim from the input.
Decoding is greedy with reasoning disabled, and a reply that fails strict parsing or the quotation check counts as no output.
The model was not tuned on our data. It was released on 14 August 2026, so CVE records published later cannot have been in its training data, although related advisories or code may have been public earlier; we report those CVEs as a separate split.

\subsection{Results}

\begin{table*}[t]
\centering
\caption{Publication-day matching on the same CVEs: CVEs with a true product among the output (\%) / micro product precision (\%). Top-1 outputs the first retrieved candidate alone. The ceiling is the share with a true product among the 20 candidates.}
\label{tab:recovery}
\begin{tabular}{lrccccr}
\toprule
Cohort & $n$ & CNA-norm. & Descr. rules & Top-1 & Model & Ceil. \\
\midrule
KEV 2023--26 & 720 & 42.8 / 76.1 & 58.8 / 67.8 & 62.2 / 62.3 & 68.6 / 74.3 & 77.1 \\
After release day & 9,675 & 51.5 / 78.4 & 76.3 / 70.8 & 77.9 / 77.9 & 79.1 / 78.2 & 88.5 \\
\quad of which KEV & 56 & 50.0 / 71.2 & 60.7 / 60.3 & 62.5 / 62.5 & 75.0 / 62.9 & 80.4 \\
\bottomrule
\end{tabular}
\end{table*}

On the 720 KEV CVEs, model selection finds at least one product that NVD eventually lists on the publication day for 68.6\%, against 58.8\% for the best rules (Table~\ref{tab:recovery}).
The paired difference is 9.9 points [7.1, 12.6], with higher precision as well (+6.5 [3.0, 9.7]).
The first retrieved candidate alone already finds a true product for 62.2\%, more than the rules, at 62.3\% precision; the model's selection adds 6.4 points to that share and 12.0 to precision.
This comparison credits a match to any one affected product.
Section~\ref{sec:chain-llm} tests whether the extra matches lead to more remediations before KEV listing when tickets are scarce.

On the 9,675 CVEs published after the model's release day the advantage is smaller but holds: +2.8 points [2.2, 3.5] in the share of CVEs matched and +7.4 [6.7, 8.0] in precision.
Only 56 of them are KEV-listed.
Against the first retrieved candidate, the model adds 1.2 points [0.6, 1.8] to the share matched on this split and nothing measurable to precision (+0.3 [$-0.6$, 1.1]); its margin over retrieval is clearer on KEV CVEs (+6.4 [4.0, 8.8] on the 720).

NVD's analysis also selects which CVEs enter this split.
Of the 36,862 CVEs published after the release day through 26 October 2026, only 9,675 (26\%) had final NVD product data and could be scored.
CVE volume rose throughout 2026, from 140 a day in January to 558 in October, so this split holds 505 CVEs a day against 224 earlier in the year; the rise is gradual and does not begin at the release day.
Scored month by month (post-hoc), the model's paired advantage in the share matched is +1.3 points [0.2, 2.3] in August, +4.6 [3.6, 5.6] in September and +0.9 [$-0.2$, 2.1] in October, so it is uneven across the split and clearest in September.
By 26 October 2025, NVD had product data for 39\% of CVEs published in the same weeks of 2025.
Since April 2026, NIST has prioritised CVEs in KEV and in federal or critical software (\S\ref{sec:background}).
CVEs assigned by Microsoft, Chrome and Oracle make up 47\% of the scored CVEs and 18\% of all CVEs published in the window.
The higher ceiling and precision may therefore reflect which CVEs NVD chose to analyse and may not transfer to all new CVEs.

The model's advantage is not uniform across all CVE cohorts.
On the year-stratified samples of scorable CVEs from 2023 to 2025, it matches more CVEs than the rules but at lower product precision: paired differences (model minus rules) in matched share and micro precision are $+11.4$ [$+9.9$, $+12.8$] and $-17.5$ [$-22.3$, $-12.6$] percentage points in 2023 ($n=2{,}639$), $+9.3$ [$+7.9$, $+10.8$] and $-13.0$ [$-17.6$, $-7.3$] in 2024 ($n=2{,}196$), and $+6.6$ [$+5.1$, $+8.2$] and $-11.4$ [$-16.1$, $-6.8$] in 2025 ($n=1{,}736$), reversing to $+3.2$ [$+2.6$, $+3.9$] and $+7.0$ [$+6.2$, $+7.6$] in 2026 ($n=10{,}736$), where NVD prioritisation concentrates scorable CVEs.
This recall--precision trade-off on general CVEs explains why adding the selector in the full decision chain (\S\ref{sec:chain-llm}) enlarges ticket spend outside the NVD product reference.

The model reaches 89\% of what its candidates allow, so the candidate list, not the choice among candidates, limits it.

\subsection{Why the remaining KEV CVEs are missed}

We divide the 720 KEV CVEs by where publication-day matching stops; 494 are matched (by year in Table~\ref{tab:decomposition}).
For 84 of the 720 no affected product had a dictionary entry by the publication day, so no method restricted to the dictionary can match them.
For 81 an entry existed but was not among the 20 candidates, and for 61 a correct candidate was offered but not selected: in 55 the model answered none or chose only wrong ones, and in 6 it gave no valid reply.
These three causes are of similar size, so no single fix closes most of the gap.
Two candidate improvements frozen in advance raised candidate recall for KEV CVEs by only 0.9 points, short of the 3 points we had required before rerunning the model, so we did not rerun it.
Missing dictionary entries matter little inside the sampled inventories of Section~\ref{sec:chain}, where 1 of 167 addressable KEV CVEs lacks one, but they matter for specialised inventories: 2 of the 5 in the industrial control inventory.

\section{The Decision Chain Under Dated and Snapshot Inputs}\label{sec:chain}

A defender who learns of a new CVE has to answer two questions with what is public that day: does it affect my assets, and is it among the few I can fix today?
We replay both decisions day by day and change one input at a time, so that each difference in outcome can be traced to the information that caused it.

\subsection{Design}\label{sec:chain-design}

We draw 200 synthetic inventories of 50 version-free (part, vendor, product) triples each, sampling without replacement within each inventory.
Weights count CVEs listing each triple as vulnerable in NVD on 31 December 2023. Deployment frequencies are unknown.
We set the date-derived seed 20261123 in \texttt{TASK\_decision\_chain.md} on 23 November 2026, after the retrospective window closed on 26 October 2026 and before the replay ran.
Neither scoring truth nor KEV labels enter the draws.
Three hand-built inventories (enterprise IT, perimeter devices, industrial control) illustrate the mechanism but are not used for inference.
The cohort is every CVE published from 1 January 2024 to 27 August 2026.
Each inventory is replayed independently at every UTC day close until 26 October 2026 (1,030 days), starting with an empty queue, so every CVE is followed for at least 60 days.
A rejected CVE leaves the queue on the day of its rejection, and a remediation takes effect on the day it is selected and is permanent.

Three matchers decide when a CVE enters an inventory's queue.
\Mdated admits it on the first day its visible product data match the inventory: the NVD vulnerable triples and the CNA/ADP affected-product entries as they stood that day, the latter mapped to dictionary entries created by that day at a 0.85 similarity threshold (\S\ref{sec:recovery}).
An admitted CVE stays in the queue even if a later change removes the match.
The oracle \Msnap admits every CVE that final NVD truth marks as affected, on its publication day.
\Mterm applies the rules of \Mdated to the product fields as they stood on 26 October 2026 and admits on the publication day, which separates the timing of the fields from the matcher.

Both ranking arms use one rule, which we call Two-tier.
A CVE with a CVSS score of at least 9.0 and an age of at most three days goes first, ordered by CVSS; the rest of the queue is ordered by EPSS, with ties going to the newer publication and then the lower identifier.
\Rdated reads, on each day, the highest CVSS score any scorer had published by then and that day's EPSS file; \Rsnap reads final CVSS and the EPSS scores of 26 October 2026.
In every arm a CVE already in KEV is placed ahead of all unlisted CVEs from its listing day on.

Tickets are scarce.
Let $A(d)$ be the number of truly affected CVEs published up to day $d$.
The cumulative allowance is $C(d)=\lfloor c\,A(d-1)\rfloor$ with $c=0.15$, so day $d$ offers $C(d)-C(d-1)$ tickets, and unused tickets expire at the end of the day.
The allowance is the same in every arm of an inventory, so truth sizes the budget but never orders the queue.
It still uses a count no defender had on day $d$, and with the empty starting queue and same-day remediation it makes absolute coverage a property of this replay, not of what a security team could fix.
We keep it as the primary design because it was fixed before any replay outcome was read and because sizing tickets to true arrivals holds remediation capacity proportional to workload as CVE publication volume grows across 2024--2026, preventing secular growth from confounding capacity over time; a constant budget fixed beforehand from 2023 data gives an overstatement of 56.7 points for the EPSS-based policy and 9.7 for the CVSS ordering (\S\ref{sec:chain-sensitivity}).

A KEV-listed CVE is \emph{addressable} if it affects the inventory and is listed after publication and within the replay, and \emph{covered} if it is remediated strictly before its listing day; coverage is the covered share of addressable CVEs.
A CVE can thus count as covered even if exploitation had already begun (\S\ref{sec:discussion}).
An uncovered CVE that was admitted before listing is a ranking or capacity miss, and any other uncovered CVE is a matching miss.
All contrasts are paired within an inventory.
Total overstatement is coverage under \Msnap/\Rsnap minus coverage under \Mdated/\Rdated.
The oracle-matching effect switches only the matcher and the ranking effect only the scores, both starting from \Mdated/\Rdated, and the interaction is what remains of the total.
We report percentiles and counts of signs across the sampled inventories.
Intervals for medians come from a two-stage bootstrap that resamples the 200 inventories and, independently, the publication weeks they share (10,000 draws); they are conditional on the replay schedules that were realised, since a draw does not re-simulate the competition for tickets.
For the named inventories, 95\% intervals resample Monday-to-Sunday publication weeks, paired across arms (10,000 draws).

\subsection{Results}\label{sec:chain-results}

\begin{figure}[t]
\centering
\includegraphics[width=\columnwidth]{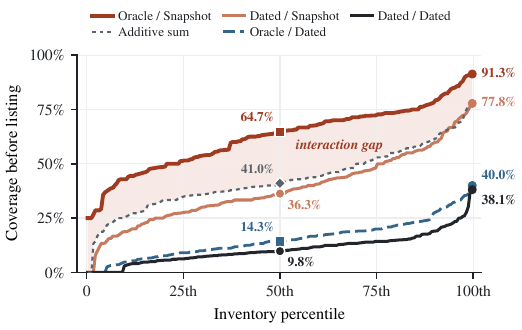}
\caption{Coverage before KEV listing across the 200 sampled inventories at a 15\% budget, by matcher and score clock. Each curve sorts the 200 inventories on its own, with medians marked at the 50th percentile and maxima at the right. The dotted line adds the two single-factor shifts per inventory (\Msnap/\Rdated{} $+$ \Mdated/\Rsnap{} $-$ \Mdated/\Rdated{}); the gap above it comes from using snapshots for both inputs (Table~\ref{tab:chain-effects}).}

\label{fig:chain-2x2}
\end{figure}

\begin{table}[t]
\centering
\caption{Paired effects within inventory (percentage points) and counts of their signs over 200 inventories.}
\label{tab:chain-effects}
\begin{tabular}{lrrrrrr}
\toprule
Effect & Q25 & Median & Q75 & $+$ & $0$ & $-$ \\
\midrule
Total & +43.9 & +52.4 & +59.3 & 200 & 0 & 0 \\
Oracle matching & 0.0 & +3.2 & +7.7 & 117 & 71 & 12 \\
Ranking & +19.0 & +27.2 & +36.4 & 195 & 5 & 0 \\
Interaction & +11.1 & +19.0 & +27.1 & 196 & 4 & 0 \\
\bottomrule
\end{tabular}
\end{table}

In this controlled replay, with the information visible on each day, the median inventory fixes 9.8\% [3.0, 17.1] of later-exploited vulnerabilities before CISA lists them (Figure~\ref{fig:chain-2x2}).
Absolute shares depend on the replay design (\S\ref{sec:chain-design-conflict}); we interpret only the paired contrasts between arms.
Evaluated with snapshots, the same procedure appears to fix 64.7\% [49.3, 76.8].
With dated matching, the P10--P90 ranges are 3.3--19.0\% with dated scores and 18.8--59.6\% with snapshot scores. With oracle matching, the ranges are 4.8--27.3\% and 42.9--78.2\%, respectively.
The overstatement is positive in all 200 inventories, with a median of 52.4 percentage points [38.5, 64.0] (Table~\ref{tab:chain-effects}); it is positive in every bootstrap draw.
The 200 inventories are not 200 independent samples of exploitation: they share 167 distinct addressable KEV CVEs, which form 6,261 CVE--inventory pairs, so each CVE appears in 37.5 inventories on average.
Resampling the 167 CVEs instead, each with all its pairs (post-hoc), gives almost the same intervals: [40.2, 62.5] for the overstatement and [10.7, 26.9] for the interaction, both positive in every draw, and [0.0, 6.4] for the field-timing effect with dated scores. Leaving out any single CVE keeps the median overstatement between 51.1 and 54.4 points; the ten largest CVEs hold a quarter of the pairs.
Medians of paired differences do not add up: the overstatement is not the difference of the two median coverages, and the three components in Table~\ref{tab:chain-effects} do not sum to it.

The two gaps compound.
Switching only the scores raises coverage by a median of 27.2 points; switching only the matcher from the dated rules to the oracle raises it by 3.2 (the oracle-matching effect).
With snapshot scores, median coverage rises from 36.3\% to 64.7\% when matching switches from dated fields to the oracle.
The interaction quantifies this dependence. Its median is 19.0 points, and it is positive in 196 inventories.
The interaction is what a product of two shares produces: coverage is the share of pairs admitted before listing times the share of admitted pairs that receive a ticket before listing.
Pooled over the 6,261 pairs, the dated matcher admits 56.4\% in time and the oracle all of them; an admitted pair is ticketed in time for 19.9\% (dated matcher) and 16.6\% (oracle) with dated scores, and for 67.3\% and 63.1\% with snapshot scores.
Product timing moves the first share and score timing the second; snapshots raise both.

Under \Mdated, matching misses account for a median of 45.1\% of uncovered cases with dated scores and 71.4\% with snapshot scores.
Across sampled inventories, the median share of spent tickets on verifiable false matches is at most 0.6\% under dated matching. The corresponding median for unverifiable matches is at most 0.5\%.
In the three illustrative inventories, snapshot inputs raise Two-tier coverage from 2 to 13 of 16 addressable KEV CVEs for enterprise IT, from 1 to 3 of 13 for perimeter devices, and from 0 to 2 of 5 for industrial control, where the entire gain comes from the interaction.

The terminal matcher \Mterm isolates the timing of the product fields.
With final fields and scores it reaches a median coverage of 64.7\% and a paired overstatement of 52.3 points, positive in all 200 inventories, and it reproduces the oracle's admissions: their paired gap has a median of zero under both score clocks and is nonzero in six inventories with dated scores and seven with snapshot scores.
Holding the matcher fixed and changing only the product fields it reads, from dated to final, raises coverage by a median of 3.1 points with dated scores and 21.8 points with snapshot scores (the field-timing effect).
Both matchers use product data from NVD, and Section~\ref{sec:truth} tests the sensitivity of the replay to augmenting that reference.
Under \Mterm, CNA/ADP admissions outside the NVD reference consume 1.02\% of spent tickets with dated scores and 0.92\% with snapshot scores, including admissions that cannot be verified against the reference.
The illustrative industrial control inventory spends four of its nine tickets on such matches with dated scores and three with snapshot scores.

\subsection{Which score creates the overstatement}\label{sec:chain-scores}
\begin{figure}[t]
\centering
\includegraphics[width=\columnwidth]{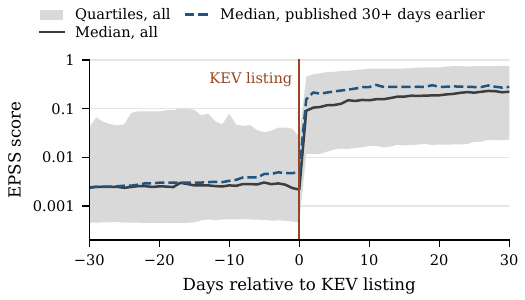}
\caption{EPSS scores of KEV-listed CVEs on the days around their listing, for the 377 CVEs published from January 2024 to 27 August 2026 and listed after publication, and for the 174 with at least 30 days of observation on either side of the listing. Daily summaries use the scores available that day; the vertical axis is logarithmic.}
\label{fig:epss-listing}
\end{figure}

The size of the overstatement depends on which score is looked ahead.
The snapshot ranking uses EPSS as published at the end of the window.
For a CVE published two years earlier, that score is computed after any exploitation was observed.
EPSS v3 takes KEV membership, Project Zero and ZDI listings, public exploit code and scanner templates as input features~\cite{jacobs2023enhancing}, so a v3 score downloaded after a CVE is listed can encode the very event our endpoint measures.
Our snapshot scores come from a later model, whose feature list is not published in the same detail, so we do not attribute the overstatement to any one feature.
The daily files show the rise directly (Figure~\ref{fig:epss-listing}).
For the 377 CVEs of 2024--2026 that were listed after publication, the median EPSS score is 0.002 on the day before listing, 0.09 on the day after, 0.15 a week after and 0.22 a month after.
Of the 341 CVEs scored on both days, 97.7\% score higher a week after listing than the day before.
EPSS estimates exploitation activity in the following 30 days, not KEV listing, and Figure~\ref{fig:epss-listing} shows only CVEs that were later listed.
The figure therefore describes how scores move around the listing; it does not measure how well early scores rank these CVEs among their peers.
The rise appears under each of the three model versions in force during the window, and among the 174 CVEs published at least 30 days before listing, a group that is fixed across the plotted days.

A retrospective evaluation that downloads current EPSS scores may therefore rank old CVEs partly by their outcome, as some studies do~\cite{shimizu2026chaining}.
Point-in-time evaluations of EPSS alone have reported this bias~\cite{paul2026epss,martinuz2026ties}; here we measure it inside the full decision chain.

Two sensitivities separate this effect.
When the non-KEV queue is ordered by CVSS alone, the median overstatement falls to 11.0 points [2.4, 18.3], positive in 98.4\% of bootstrap draws: coverage moves from 18.6\% to 28.8\%, and switching the scores on their own changes nothing in the median inventory.
When it is ordered by EPSS alone, the overstatement rises to 57.6 points.
The headline is therefore specific to the EPSS-based policy.
The 52.4 and 11.0 points are what retrospective evaluations of two different policies would overstate, not two parts of one effect: both policies keep KEV-listed CVEs ahead of the rest, and only the order of unlisted CVEs differs.
Even the CVSS-only figure is a large error for an evaluation: it is more than half of what that policy achieves with dated inputs.

\subsection{Rankings a defender can run}\label{sec:chain-executable}

\begin{table}[t]
\centering
\caption{Day-executable rankings of unlisted CVEs (dated scores; KEV-listed CVEs first in every arm, by dated Two-tier). Median coverage (\%) under the dated, terminal and oracle matchers, and the median paired field-timing effect (terminal minus dated, percentage points) with its 95\% interval. $^{\dagger}$Exploratory, added after the other rows were seen.}
\label{tab:chain-executable}
\footnotesize
\setlength{\tabcolsep}{3.5pt}
\begin{tabular}{lrrrl}
\toprule
Ranking & Dated & Term. & Oracle & Field timing \\
\midrule
FIFO & 0.0 & 1.9 & 1.9 & 0.0 [0.0, 0.0] \\
LEV & 6.1 & 7.2 & 7.2 & 0.0 [0.0, 0.0] \\
Newest first & 7.2 & 12.5 & 13.4 & +4.9 [0.0, 10.4] \\
EPSS & 7.5 & 10.4 & 11.0 & +2.1 [0.0, 4.7] \\
Two-tier & 9.8 & 14.3 & 14.3 & +3.1 [0.0, 6.5] \\
SSVC, then EPSS & 10.2 & 13.5 & 13.5 & +2.1 [0.0, 4.1] \\
CVSS & 18.6 & 25.0 & 25.0 & +5.9 [0.0, 10.2] \\
\midrule
EPSS percentile$^{\dagger}$ & 13.8 & 20.7 & 20.8 & +5.9 [0.0, 10.0] \\
Two-tier, snapshot & 36.3 & 64.7 & 64.7 & +21.8 [13.0, 32.7] \\
\bottomrule
\end{tabular}
\end{table}

The 3.1 and 21.8 points of field timing compare a ranking a defender could run with one no defender had, so they cannot show whether late product data cost more as a usable ranking improves.
We therefore replayed seven rankings that read only the scores of each day (Table~\ref{tab:chain-executable}).
In every arm KEV-listed CVEs keep the same place ahead of the rest, in dated Two-tier order, and only the order of unlisted CVEs changes.
That prefix is not a confound: ordering the listed CVEs first-in-first-out instead leaves coverage unchanged in all 200 inventories, because a listed CVE can no longer be covered and uses a ticket whatever its order.

Measured by oracle coverage, the best of these rankings is CVSS, at 25.0\%, ahead of Two-tier (14.3\%) and EPSS (11.0\%).
Among the seven rankings tested, under this inventory distribution and budget, none loses more than 5.9 points to late product data, and the paired difference in field-timing effect between CVSS and Two-tier is 0.0 points [0.0, 5.0].
Late product data cost 21.8 points only under a ranking that reaches 64.7\% coverage with perfect matching, more than twice the best ranking available on the day.
In points these costs are small because the rankings cover little, but earlier admission changes which pairs are covered as well as how many.
With dated Two-tier scores, the dated matcher covers 703 of the 6,261 pairs and the oracle 1,041; the two sets share 626 pairs, so the oracle retains 60\% of its coverage under the dated matcher and 77 pairs are covered only by the dated matcher.
The retained share is 63\% under EPSS and 64\% under CVSS, and 29\% under Newest first, where the oracle covers 905 pairs and the dated matcher 582 but only 264 are common.

One further ranking was added after these results were seen and is exploratory.
Raw EPSS scores of newly published CVEs are low, so a queue ordered by raw score places them behind older ones.
Ordering instead by the percentile of a CVE's score among CVEs published in the same week, read from the same day's file, raises coverage under the dated matcher from 7.5\% to 13.8\% in the median inventory and from 9.5\% to 14.5\% pooled over pairs, a paired pooled difference of 5.0 points [1.4, 9.7], with a higher coverage in 154 inventories and a lower one in 4.
Against Newest first, which also favours recent CVEs, the difference is 5.2 points [$-3.1$, 13.9], so the gain cannot be attributed to the scores alone.
It stays below the CVSS ordering, by 5.0 pooled points [0.7, 10.4] and among pairs whose CVE was listed within seven days of publication its gain over raw EPSS is 3.9 points [0.1, 9.8], with one CVE contributing 63 of the 99 added pairs.

\subsection{Which rule wins depends on the replay design}\label{sec:chain-design-conflict}
The comparisons in this subsection were chosen after the per-inventory results were seen and are exploratory.
With the inputs of each day, ordering unlisted CVEs by the highest CVSS score from any scorer beats Two-tier in the per-inventory replay by a median of 7.7 points, ahead in 172 inventories and behind in 2.
In a whole-catalogue replay, which keeps one queue for every published CVE and a daily budget of 15\% of recent arrivals, the same ordering trails: it covers 44.0\% of the 377 addressable CVEs and Two-tier 49.1\%, a difference of $-5.0$ points [$-8.6$, $-1.6$].
The reversal survives three tie rules but not a change of scorer: an ordering by CVSS scores from sources other than NVD and CISA's ADP container leads Two-tier in both designs (Appendix~\ref{app:design}).
Snapshot scores inflate coverage in the whole catalogue too, from 49.1\% to 73.7\% for Two-tier, although that replay does not vary product matching.
A retrospective comparison of remediation rules should therefore report its design, scorer and tie rule and show whether the ranking survives a change in each; we do not recommend a rule on this evidence.

\subsection{Sensitivity}\label{sec:chain-sensitivity}

\begin{table*}[!tp]
\centering
\caption{Sensitivity of the $2\times2$ replay. $n$ counts inventories with at least one addressable KEV CVE out of 200. The four columns give median coverage (\%) by matcher/score clock (D = dated, O = oracle, S = snapshot). Total is the median within-inventory difference O/S minus D/D in percentage points, with positive/zero/negative counts. Inventory variants use new draws with the original seed.}
\label{tab:chain-sensitivity}
\small
\begin{tabular*}{0.94\textwidth}{@{\extracolsep{\fill}}llrrrrrr@{}}
\toprule
Design & Ranking & $n$ & D/D & D/S & O/D & O/S & Total ($+/0/-$) \\
\midrule
Primary & Two-tier & 200 & 9.8 & 36.3 & 14.3 & 64.7 & +52.4 (200/0/0) \\
 & CVSS only & 200 & 18.6 & 20.5 & 25.0 & 28.8 & +11.0 (162/19/19) \\
\midrule
NVD-only matcher & Two-tier & 200 & 7.1 & 21.4 & 14.3 & 64.7 & +55.6 (200/0/0) \\
With recovery rules & Two-tier & 200 & 10.3 & 36.4 & 14.3 & 64.7 & +52.5 (200/0/0) \\
EPSS-only ranking & EPSS & 200 & 7.5 & 38.1 & 11.0 & 68.8 & +57.6 (200/0/0) \\
\midrule
Budget 20\% & Two-tier & 200 & 12.1 & 37.6 & 19.1 & 68.3 & +54.1 (200/0/0) \\
 & CVSS only & 200 & 22.2 & 24.4 & 33.3 & 33.3 & +12.5 (164/19/17) \\
Budget 30\% & Two-tier & 200 & 16.4 & 40.7 & 27.3 & 73.9 & +53.1 (200/0/0) \\
Pre-replay budget & Two-tier & 200 & 10.3 & 42.7 & 17.2 & 68.6 & +56.7 (200/0/0) \\
 & CVSS only & 200 & 20.0 & 21.6 & 29.2 & 30.8 & +9.7 (151/23/26) \\
Trusted reconstruction & Two-tier & 200 & 10.6 & 39.7 & 16.8 & 70.3 & +58.3 (200/0/0) \\
\midrule
20 products & Two-tier & 197 & 5.3 & 28.6 & 8.3 & 57.1 & +50.0 (171/26/0) \\
 & CVSS only & 197 & 12.0 & 14.3 & 21.2 & 24.0 & +6.3 (112/69/16) \\
100 products & Two-tier & 200 & 12.0 & 40.2 & 18.5 & 63.6 & +51.7 (200/0/0) \\
 & CVSS only & 200 & 20.0 & 23.2 & 26.4 & 32.3 & +12.0 (183/6/11) \\
Applications only & Two-tier & 200 & 15.4 & 43.9 & 21.6 & 56.4 & +35.7 (178/21/1) \\
 & CVSS only & 200 & 20.0 & 33.3 & 28.3 & 40.0 & +16.7 (152/46/2) \\
OS and hardware only & Two-tier & 200 & 10.6 & 35.6 & 13.7 & 61.7 & +50.0 (197/3/0) \\
 & CVSS only & 200 & 18.7 & 20.0 & 24.8 & 29.0 & +10.5 (178/7/15) \\
Five vendors & Two-tier & 174 & 4.4 & 31.3 & 11.1 & 50.0 & +40.0 (156/18/0) \\
 & CVSS only & 174 & 7.4 & 21.1 & 19.2 & 25.0 & +12.5 (122/37/15) \\
Uniform weights & Two-tier & 70 & 0.0 & 0.0 & 0.0 & 0.0 & 0.0 (26/43/1) \\
 & CVSS only & 70 & 0.0 & 0.0 & 0.0 & 0.0 & 0.0 (15/54/1) \\
\bottomrule
\end{tabular*}
\end{table*}

Table~\ref{tab:chain-sensitivity} shows how the estimated overstatement varies with the budget, matcher, ranking and inventory design.
The primary task brief fixed the 15\% and 30\% budgets, matcher, ranking and trusted-history checks before the $2\times2$ replay. A follow-up brief added the 20\% budget and inventory variants after we saw the primary medians.
A budget fixed from 2023 data gives 56.7 points. Restricting the primary analysis to the 115 KEV CVEs listed within 60 days of publication gives 45.2 points [28.6, 60.0] with equal follow-up.
Matching with NVD configurations alone enlarges the interaction to a median of 32.7 points.

Three exploratory checks test the robustness of these contrasts against remediation delays, earlier exploitation clocks and product versions (Appendix~\ref{app:extra}).
With ticket selection days fixed, adding 1, 3 or 7 days to every remediation keeps median Two-tier overstatement at 50.0, 47.6 and 41.2 points, positive in all 200 inventories.
Replacing the KEV deadline on the archived schedules with the earliest dated evidence from our four structured sources (\S\ref{sec:data}, earlier than KEV for 32 of 167 CVEs) yields a median Two-tier overstatement of 45.0 points [30.8, 57.8] across all 6,261 pairs (positive in all 200 inventories; interaction 15.8 points) and 55.2 points across the 5,080 pairs whose evidence postdates publication; CVSS-only overstatement is 6.6 and 8.0 points.
Using instead the earliest public exploitation statement from our LLM web search (predating KEV for 119 of 167 CVEs; 27 of 40 sampled pre-listing reports confirmed by a human checker) gives 39.6 points [26.1, 50.9] overall (positive in 199 inventories; interaction 15.6 points) and 66.7 over the 3,706 post-publication pairs.
Even after filtering matches by the highest product version in the late-2023 CPE dictionary across the first 20 sampled inventories, pooled Two-tier overstatement remains 42.8 percentage points and stays positive in 19 of 20 inventories (versus 50.6 unfiltered), with 407 of 857 products lacking a concrete dictionary version.

Only uniform sampling yields a zero median overstatement: giving every product with at least one CVE equal weight leaves 130 of 200 inventories with no addressable KEV CVE, and among the 70 eligible inventories in Table~\ref{tab:chain-sensitivity}, 43 have zero overstatement (41 remain at zero coverage even under oracle matching and snapshot scores, while 26 stay positive and 1 is negative).

\subsection{Publication-day model selection in the chain}\label{sec:chain-llm}

We tested whether earlier product matches lead to more remediations before KEV listing.
The selector of Section~\ref{sec:recovery} reads a CVE record on its publication day and picks the affected products among 20 dictionary entries that existed that day; we applied it to the 88,081 cohort CVEs with at least one candidate in an inventory.
A selected product puts the CVE in that inventory's queue on the publication day, and an invalid or missing reply selects nothing.
We compare the dated rules (\Mdated) with their union with the model, which takes the earlier of the two admissions, and with the model alone.
Both rankings use dated scores and put listed CVEs first.
Only truly affected CVEs increase the ticket allowance, so false matches compete for tickets.

At the 15\% budget, adding the selector changed the median inventory's coverage by zero points $[0,0]$ under both rankings: 24 inventories gained, 142 tied and 34 lost under Two-tier, and 56, 125 and 19 with unlisted CVEs ordered by CVSS.
Because the pre-specified median and its interval were both zero, we added an exploratory pooled measure, the share of the 6,261 addressable pairs remediated before listing.
It changed by $-0.21$ points [$-1.03$, $+0.51$] under Two-tier and by $+0.86$ [$-0.65$, $+3.01$] under CVSS.
Neither pooled shift differs statistically from zero, and their 95\% intervals exclude coverage gains above 0.6 percentage points under Two-tier and 3.1 points under CVSS.

\begin{figure}[t]
\centering
\includegraphics[width=\columnwidth]{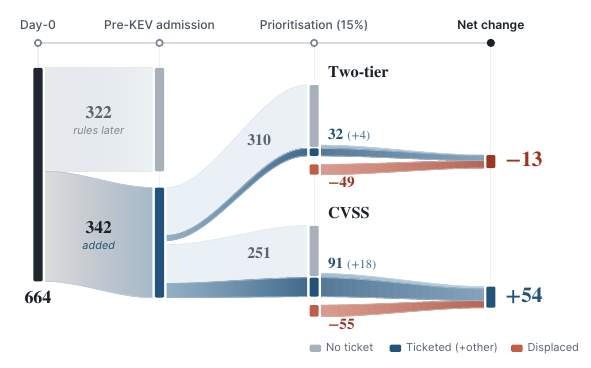}
\caption{Where the model's publication-day matches go, out of 6,261 addressable KEV CVE--inventory pairs at the 15\% budget (Qwen3.8 added to the dated rules). From left to right: the 664 pairs only the model admits on Day-0, of which the rules admit 322 later before listing; the remaining 342 timely admissions under Two-tier and CVSS prioritisation, split by whether they receive a ticket before listing (with other pairs that gain one shown in parentheses), alongside pairs that had a ticket under the rules and no longer do (displaced; some are ticketed later) and the resulting net change in covered pairs.}

\label{fig:admission-flow}
\end{figure}

The extra matches are real, but few of them reach a ticket (Figure~\ref{fig:admission-flow}).
On the publication day the rules admit 2,654 of the 6,261 pairs and the union 3,318.
The rules would admit 322 of the 664 added pairs later but still before listing, which leaves 342 added timely admissions.
Only 32 of them receive a ticket before listing under Two-tier, and 91 under CVSS, while other pairs that the rules had covered are displaced, for a net change of $-13$ and $+54$ pairs.
Both arms spend almost the whole allowance, and the union also admits 42,409 pairs that the rules never admit; the share of tickets spent outside the product reference rises from 1.55\% to 4.17\% under Two-tier.
Matching misses thus fall from 2,730 to 2,388, and ranking or capacity misses rise by about as much.

The model alone does worse than the rules, with a paired median change of $-3.12$ points under Two-tier (24 gains, 53 ties, 123 losses) and $-2.06$ under CVSS (51, 44, 105).
Doubling the budget to 30\% and repeating the experiment with a second model, Qwen4-35B-A3B-FP8~\cite{qwen2026qwen4}, leave the median change at zero and every pooled interval spanning zero, and pooled Two-tier coverage stays below CVSS in every arm (Appendix~\ref{app:reproduction}).

\section{Sensitivity to the Product Reference}\label{sec:truth}

The replay scores applicability against vulnerable product triples in the final NVD feeds.
The terminal-field control also reads NVD configurations, so agreement between its admissions and the oracle can arise from coverage and naming shared by those two NVD inputs.
We use external advisories to measure gaps in the NVD reference and to test how changes to that reference affect the original replay.

\subsection{Constructing the reference sets}

We start with the final NVD triples ($T_{\mathrm{NVD}}$) and add two external product sets.
For Microsoft Security Response Center (MSRC)~\cite{msrc2026api}, we extract CPE triples from products marked Known Affected in the latest monthly CVRF document containing each CVE.
For the GitHub Advisory Database~\cite{github2026advisory} and Debian Security Tracker~\cite{debian2026tracker}, we extract reviewed advisory packages and Debian source packages, excluding Debian package links marked unaffected across all tracked releases.
To map packages to CPE, we choose the triple that co-occurs with each package on the most distinct CVEs published before 2024.
We retain a mapping if it has at least three supporting CVEs and accounts for at least 80\% of that package's CVEs in the mapping cohort with any final NVD triple.
The resulting package vocabulary uses final NVD names, and the sources can differ in which products and downstream packages they cover.

We compare $T_{\mathrm{NVD}}$ with the union of all three product sets ($T_{\mathrm{union}}$).
A separate restriction ($T_{\mathrm{agree}}$) keeps only CVEs whose nonempty NVD set exactly equals the union of the two external sets.
We use the external snapshots as retrospective references and leave the dated matching inputs unchanged. The MSRC and Debian snapshots were retrieved after the replay cutoff.
The union retains any erroneous triples already in NVD and cannot resolve version ranges, Boolean applicability constraints or deployment.

\subsection{Coverage and effect on the replay}

Of the 75,918 catalogue CVEs without a final vulnerable NVD triple, the external sources supply triples for 11,097 (14.6\%).
For 2026 publications, they supply 8,792 of 48,503 (18.1\%).
Every such addition in the 2021--2026 publication cohorts concerns a CVE with no KEV listing by the evaluation cutoff.
Product-level discrepancies remain among CVEs with an NVD triple.
Among the 38 KEV CVEs published in 2026 with both MSRC and NVD triples, just two have identical sets.
Differences can reflect naming or scope, so this comparison does not establish which set is correct.

Under $T_{\mathrm{union}}$, the combined NVD and CNA/ADP matcher retains higher matchability than NVD alone at publication and KEV listing in every 2023--2026 publication cohort.
The only change in the matchable counts is on the 2024 listing day, when both methods gain one match.
The combined matcher goes from 120 to 121 of 160, and the NVD-only matcher goes from 58 to 59 of 160.

We then rerun the original oracle-based $2\times2$ with the same inventories, cohort window and policy (\S\ref{sec:chain-design}).
Each reference determines which CVEs count as affecting each inventory and thus the addressable KEV denominator, oracle admissions and ticket allowance.
The allowance is held fixed across the four arms within a reference.
The augmented reference increases the number of replay CVEs with a usable product set from 94,128 to 99,730.
With the augmented reference, the median paired overstatement moves from 52.4 to 53.1 percentage points and remains positive in every sampled inventory (Table~\ref{tab:truth-replay}).
The median interaction moves from 19.0 to 18.8 points.
This sensitivity analysis concerns the oracle-based comparison; the terminal-field control uses $T_{\mathrm{NVD}}$ throughout.

\begin{table}[t]
\centering
\caption{Oracle-based replay by product reference. Effects are medians of within-inventory differences in percentage points. Only sampled inventories with an addressable KEV contribute.}
\label{tab:truth-replay}
\begin{tabular}{lrr}
\toprule
 & NVD & Union \\
\midrule
Eligible inventories & 200 & 200 \\
Positive total effects & 200 & 200 \\
Total overstatement & $+52.4$ & $+53.1$ \\
Matching & $+3.2$ & $+3.2$ \\
Ranking & $+27.2$ & $+27.3$ \\
Interaction & $+19.0$ & $+18.8$ \\
\bottomrule
\end{tabular}
\end{table}

The exact-agreement restriction retains 7--14 KEV CVEs per publication year in the product-matching analysis.
In the replay, it reduces the cohort from 145,774 to 12,580 CVEs and leaves 42 of the 200 sampled inventories with an addressable KEV.
The paired total is positive in eight of these and zero in 34, with a median of zero.
The restriction changes which products and CVEs enter the replay, which inventories contribute, and how many tickets they receive.
It therefore answers a different question from augmenting the reference in the original replay cohort.

\subsection{LLM-assisted audit of KEV products}\label{sec:truth-audit}

The external sources cannot settle which products a KEV CVE affects.
They supply no first product for a KEV CVE that lacks an NVD triple, and where they disagree with NVD the difference may be one of naming or scope.
We therefore audit every product triple on which the replay's KEV results could depend: for each KEV CVE in the replay cohort, the triples that meet a sampled or named inventory on the CVE's first eligible day and that the final NVD reference lists or a replay matcher admits.
This gives 658 CVE--product units for 175 CVEs and 262 product triples, 620 of them in $T_{\mathrm{NVD}}$ and 38 matcher admissions outside it. All are audited.

One human reviewer and two language models labelled the 658 units. Each judged whether any version of the product was affected and recorded the evidence and affected versions.
The task sheet showed the CVE record and the product's dictionary title, withholding reference membership, matcher admission and replay role.
The reviewer used OpenAI \nolinkurl{gpt-6.1-sol} to assist with search and reading.
Independently, \nolinkurl{claude-opus-5-5}~\cite{anthropic2026models} searched the web using the same guide and a different unit order.
The reviewer and this browsing model agreed on 653 of 658 units (99.2\%, Cohen's $\kappa = 0.92$).

A second model, \nolinkurl{deepseek-v4-pro}~\cite{deepseek2026docs}, read the evidence collected by the browsing model, without searching for additional sources.
It agreed with the assisted reviewer on 95.7\% of units ($\kappa = 0.67$). This comparison tests interpretation of the retrieved evidence. Appendix~\ref{app:reproduction} gives the model settings.
Negative verdicts are concentrated in a few CVEs. The clearest is CVE-2025-47827, an IGEL OS boot component flaw for which Microsoft issued a signature-revocation update to 15 Windows products that do not contain the vulnerable code.
After adjudicating the five disagreements between the reviewer and the browsing model, we removed 16 triples from the reference and added 23.

On the corrected reference, the joint snapshot overstatement falls only slightly, from 52.4 to 51.1 points for Two-tier (positive in all 200 inventories) and from 11.0 to 10.0 points for CVSS (positive in 160, zero in 21, negative in 19), so reference errors do not explain the overstatement.
Nearly all of the shift comes from the removals. The tiers of the audit set, the verdict counts, the adjudication rule and two variants of the corrected reference are in Appendix~\ref{app:extra}.

\section{Re-examining Existing Evaluations}\label{sec:published}
We test four published evaluations against our dated reconstruction to separate reproducible findings from artefacts of snapshot timing, label clocks and input availability.

\paragraph{Record-level check}
Martinuz and Ceravolo score CVSS and EPSS as they stood 30 days after publication and count KEV listings within 180 days at a 5\% budget~\cite{martinuz2026ties}.
For their 2025 cohort our reconstruction reproduces the cohort size, the budget, the capture counts of both scores and the CVSS tie bounds.
For early 2026 it reproduces the capture counts and tie bounds, but on 14,871 eligible CVEs rather than 15,141 (a budget of 744 rather than 758 tickets); rejected records, the daily-file rule and our release cutoff account for the difference in aggregate, though not CVE by CVE.
It agrees with all 51 of their exported positive records on score, source, version, EPSS value and publication day.

\paragraph{Aggregate check on a proxy cohort}
Koscinski et al.\ report, for 1,226 KEV CVEs, the shares whose monthly EPSS ever exceeded 0.5 or 0.9 before listing and the share never scored~\cite{koscinski2025conflicting}.
With the original identifiers unavailable, we used the first 1,226 KEV listings (through 3 December 2024) as a proxy. All three percentages agree after rounding (19.9\%, 8.3\%, 22.4\%).

In this cohort, 21.0\% exceeded 0.5 on the day before listing. Daily files capture increases and first scores missed by monthly sampling (14.3\% unscored versus 22.4\%).
On the eve of the earliest dated exploitation evidence in our sources, 10.1\% exceeded 0.5.
For 342 CVEs, that day falls before FIRST's daily series began on 14 April 2021, leaving score availability unknown.
Among the 884 inside the series the shares are 16.7\% and 14.0\%, a difference of 24 CVEs: seven had no score on the earlier day, and 17 are among the 605 scored on both days (23.3\% against 20.5\%).
For 466 of those 605 the two days coincide; among the 139 for which they differ, the share falls from 21.6\% to 9.4\%.
Dates outside the EPSS archive thus account for most of the drop.

\paragraph{Sensitivity to the decision date}
The EPSS v3 study used one decision date and private sensor data~\cite{jacobs2023enhancing}. Public v3 scores began on 7 March 2023~\cite{first2026epssdata}.
On each of 43 monthly dates, we measure the share of CVEs listed in KEV over the next 30 days that already scored at least 0.088. We use these listings as a proxy for the private labels.
Recall at this threshold ranges from 0 of 5 (1 December 2023) to 6 of 6 (1 May 2026), with a median of 33.3\% (Appendix~\ref{app:extra}).
We hold the v3 threshold fixed across the EPSS updates of 17 March 2025 and 15 June 2026, which may affect calibration.
The two extremes come from dates with few listings.
Among the 22 dates with at least ten listed CVEs this share still ranges from 8.3\% to 60.0\%, and across all 43 dates it varies more than binomial sampling around the pooled rate of 32.4\% would produce (simulated $p < 0.001$ over all dates and after dropping four dates whose outcome windows overlap the next; $p = 0.03$ over the 22 dates; 100,000 draws).

\paragraph{Availability of ranking inputs}
VulRG~\cite{jiang2025vulrg} combines CVSS exploitability, EPSS and an exploit indicator. Across 2021--2026, only 6\% to 24\% of CVEs had all three inputs at publication, and its published scenarios omit decision dates.

\section{Prospective Protocol}\label{sec:prospective}

Every retrospective year was examined while the methods in this paper took shape, so retrospective results can select methods but cannot confirm them.
We therefore froze the pipeline, the rule-based policies, the capacity setting, the endpoint and the contrasts on 22 November 2026 at 06:46 UTC (commit \texttt{69f3b3c}, protocol SHA-256 \texttt{a9dd915cf50f6ebf}), before any CVE of the first prospective cohort was published.
The freeze record (\texttt{docs/freeze-record.json} in the artefact) pins the code commit, the SHA-256 of every replay source file, the package versions, the parameters and the protocol digest, and the analysis command refuses to run if any of them differ; this freeze was recorded locally in the repository rather than in an external third-party registry.

The cohort enrols CVEs from 23 November 2026, the first full UTC day after the freeze; the intervening days from 28 October to 21 November 2026 form a separate unread temporal check cohort.
A CVE counts as exploited only if KEV lists it within 60 days of publication, so every CVE is followed for the same time.
The analysis runs on the first day with 50 addressable KEV-listed CVEs whose follow-up is complete, no earlier than day 120 and no later than day 240.
That day is determined only from publication and listing dates, so no outcome of any policy can influence it.

Three coverage contrasts are tested under the EPSS carry-forward rule frozen in that commit (rather than the strict daily omission rule of \S\ref{sec:data}), with Holm adjustment across them: the snapshot bias of a CVSS-ranked policy (snapshot minus dated scores), the two-tier rule minus EPSS, and the two-tier rule minus CVSS-any as of the decision day.
Intervals come from the paired publication-week bootstrap of Section~\ref{sec:chain-design}.
With 40 to 50 positives the 95\% interval on a paired coverage difference is about $\pm$15 to $\pm$17 points, so the first cohort can confirm only large differences; smaller ones are reported with their intervals and no claim.
The contrasts run on the whole-catalogue design with one continuous backlog, not on sampled inventories, and the first uses NVD's CVSS score.
In the retrospective replay of that design over 2024--2026, the snapshot bias of this ordering was 23.5 points [19.0, 28.1], which the first cohort could detect; the 11.0 points of the per-inventory any-scorer ordering in \S\ref{sec:chain-scores} it could not.

A second freeze will fix the methods that need learned components, including the publication-day product selection of Section~\ref{sec:recovery}, and size its cohort from the smallest difference that would matter in practice.
It will also pre-specify one contrast that is exploratory here: ordering by the EPSS percentile within the publication week minus ordering by the raw EPSS score (\S\ref{sec:chain-executable}).

\section{Discussion}\label{sec:discussion}

\subsection{Checklist for retrospective evaluations}
Five checks address the traps measured in Sections~\ref{sec:chain} and~\ref{sec:published}.
\begin{enumerate}
\item \emph{Date product and score inputs to each decision day.} Report publication-day matchability alongside terminal matchability.
\item \emph{Read each day's EPSS file and state its model version}~\cite{first2026epssdata}. Distinguish unscored CVEs from low scores, and do not backfill later scores.
\item \emph{Evaluate across multiple decision dates} rather than a single snapshot date.
\item \emph{State the exploitation label clock:} KEV listing or the earliest dated evidence of exploitation among the selected sources.
\item \emph{State the replay design, the CVSS scorer and the tie rule,} and check whether policy rankings hold when each is changed.
\end{enumerate}

\subsection{Implications for defenders}
For most KEV CVEs, the publication-day record already names an affected product (\S\ref{sec:data}). Teams can use it to investigate exposure and apply mitigations while awaiting NVD enrichment.
Under our budgets, ranking and capacity absorbed most matches added by the language model, and the share of tickets spent outside the product reference more than doubled (\S\ref{sec:chain-llm}).
Ticket counts omit triage effort and cannot establish which improvement offers the best return.
In an exploratory check, ranking by EPSS percentile within the publication week covered more pairs than raw EPSS but fewer than CVSS. The second prospective freeze will specify the percentile comparison (\S\ref{sec:chain-executable}, \S\ref{sec:prospective}).

\subsection{Limitations}

Our synthetic inventories omit versions, so queues can include CVEs affecting only versions an organisation does not run, and we do not evaluate against real enterprise deployment inventories or published SBOMs.
The version sensitivity check instead uses versions from the CPE dictionary (\S\ref{sec:chain-sensitivity}).
The LLM-assisted audit covers the KEV products relevant to the replay (\S\ref{sec:truth-audit}), using a single human annotator assisted by OpenAI \nolinkurl{gpt-6.1-sol} rather than two independent human annotators.

Coverage measures remediation before KEV listing, which can lag exploitation.
Among KEV CVEs published in 2021--2024, 28.4\% had dated exploitation evidence before NVD publication (24.1\% excluding single-day boundary cases).
For 2024--2026, an exploratory search found candidate reports predating listing for 268 of 377 CVEs listed after publication (median lead 5.5 days).
A reviewer confirmed both date and exploitation for 27 of 40 randomly sampled reports (Appendix~\ref{app:extra}).
Advancing the deadline on the archived schedules to these earlier dates or adding 1--7 days of completion delay preserves the Two-tier overstatement and interaction (\S\ref{sec:chain-sensitivity}).

The replay sets budgets from final affected CVE counts and assumes empty initial queues and immediate fixes regardless of patch availability.
Weighting by CVE count favours operating systems, browsers and the Linux kernel. Under uniform sampling, median overstatement falls to zero (\S\ref{sec:chain-sensitivity}).
Historical exploitation is held fixed, excluding attacker responses to widespread adoption~\cite{jiang2026replaymisranks}.

When we cannot undo an NVD change before late 2023, we mark the earlier state unknown. Excluding those CVEs increases overstatement.
A CVE List commit can postdate disclosure elsewhere.
Error analysis covering later years favoured the rules over the untuned model. The 2023 retrieval development set predates the relevant CNA identifier fields.
The model matched 68.6\% of 720 NVD-labelled KEV CVEs. Only 56 postdate the model's release, and earlier records may have appeared in training (\S\ref{sec:recovery}).
Both models used the same candidates, so the comparison isolates selection.

\subsection{Ethics and Open Science}
All data are public.
The release chain and reproduction entry points are documented in Appendix~\ref{app:reproduction}.
The artefact bundle contains the reconstruction code and readers, unit tests, fetch scripts with SHA-256 input provenance, the written task briefs, the prospective freeze record (\texttt{docs/freeze-record.json}), and the cited per-CVE outputs, reports and manifests behind every table and figure; raw third-party feeds are not redistributed where their licences forbid it.
The public repository is available at \url{https://github.com/Yuning-J/VulnAsOf}, and full model transcripts from the publication-day recovery and KEV audit will be added upon publication.

\section{Conclusion}\label{sec:conclusion}
Vulnerability prioritisation is a coupled decision chain in which product matching and risk ranking compete for fixed daily remediation capacity.
Evaluating such rules with retrospective snapshots does more than flatter individual scores (by a median of 52.4 percentage points for an EPSS-based policy versus 11.0 for CVSS alone).
Through a +19.0-point interaction with oracle matching, snapshots also inflate the apparent payoff of perfect asset identification and obscure how day-of product fields alter \emph{which} vulnerabilities are fixed as well as how many.

Closing the publication-day product gap, even with language models, brings little gain in timely remediation when early risk scores lag exploitation and capacity is constrained.
Our day-by-day reconstruction, evaluation checklist and frozen whole-catalogue prospective protocol provide a common baseline for defenders and researchers to evaluate matching and ranking policies on what was public each decision day.

\bibliographystyle{IEEEtran}
\bibliography{references}

\clearpage
\renewcommand{\topfraction}{0.9}
\renewcommand{\bottomfraction}{0.8}
\renewcommand{\textfraction}{0.08}
\renewcommand{\floatpagefraction}{0.85}
\renewcommand{\dbltopfraction}{0.9}
\renewcommand{\dblfloatpagefraction}{0.85}
\setlength{\textfloatsep}{8pt plus 2pt minus 2pt}
\setlength{\floatsep}{6pt plus 2pt minus 2pt}
\setlength{\intextsep}{6pt plus 2pt minus 2pt}
\setlength{\dbltextfloatsep}{8pt plus 2pt minus 2pt}
\setlength{\dblfloatsep}{6pt plus 2pt minus 2pt}
\setcounter{topnumber}{3}
\setcounter{totalnumber}{5}
\setcounter{dbltopnumber}{2}
\appendices
\section{Reproduction}\label{app:reproduction}

Every number in this paper comes from a command-line entry point under \texttt{experiments/}, run offline on pinned local inputs, and written with its input digests to a fresh directory.
Independent checks recompute headline numbers from saved outputs without importing the code that produced them.
For the model replay, the pooled analysis checks the counts against each available archived inventory outcome.
For the second model the archive covers only the 15\% budget. We replayed the same selections at 30\%.

\paragraph{Environment}
The code runs on Python 3.12.13 with dependencies installed from a hash-locked requirements file, and its unit tests run with \texttt{python -m unittest discover -s tests}.
No step needs a network connection except input retrieval and the KEV audit's model annotators, and no step needs a GPU except the local language-model runs; the saved prompts and completed sheets allow scoring and replays to be repeated without the models, while full model transcripts will be released with the permanent repository upon publication.

\paragraph{Inputs}
\nolinkurl{experiments.fetch_inputs} retrieves each raw input together with its URL, retrieval time and SHA-256 in a \texttt{provenance.tsv} file.
It takes an explicit latest allowed day and refuses to request anything after it, which keeps the days reserved for the prospective study (\S\ref{sec:prospective}) unread.
Raw third-party files are not redistributed where their licences forbid it; the provenance files identify them exactly.

\paragraph{Releases}
The reconstruction is built in steps, each reading its parent release only after checking the parent's manifest digest, and each writing a new release whose manifest pins every file by SHA-256 (Table~\ref{tab:releases}).
Readers return only CVEs that were published and not rejected on the requested day, and they distinguish a value that is unknown on that day from one that is known to be absent.
The reconstruction is packaged as day-by-CVE arrays (\(2{,}022 \times 397{,}612\) cells per daily signal) and ordered change streams.
Requiring a CVE to appear in that day's EPSS file rather than carrying forward an earlier score marks 936,448 cells unscored (0.12\% of the matrix, mostly in 2025--2026) and leaves every replay coverage figure unchanged.

\begin{table}[!htb]
\centering
\caption{Release chain. Each manifest digest is the SHA-256 of the release's \texttt{manifest.json}; the first 16 hexadecimal digits are shown.}
\label{tab:releases}
\small
\setlength{\tabcolsep}{5pt}
\begin{tabular}{rll}
\toprule
Schema & Builder (\texttt{experiments.}) & Manifest \\
\midrule
4 & \nolinkurl{build_release}, then & \\
 & \nolinkurl{build_products} & \texttt{f99bb710d3890bfd} \\
5 & \nolinkurl{build_affected_history} & \texttt{92b2620956cf24f7} \\
6 & \nolinkurl{build_evidence} & \texttt{dbbec64bcedb05fe} \\
7 & \nolinkurl{build_point_in_time_epss} & \texttt{b4411a2767ffaab1} \\
8 & \nolinkurl{build_exploit_code} & \texttt{5ce7cbc072b22ece} \\
\bottomrule
\end{tabular}
\end{table}

\paragraph{Results}
Table~\ref{tab:entry-points} maps each section to its entry points and checks.
All bootstrap intervals use 10,000 draws with fixed seeds, recorded in each output directory.
The decision-chain replay reads the schema-7 release; the inventories are drawn from the NVD state of 31 December 2023 using date-derived seed 20261123, set on 23 November 2026 in \texttt{results/tasks/TASK\_decision\_chain.md} after the retrospective data window closed on 26 October 2026 and before the replay ran.

\begin{table*}[!tp]
\centering
\caption{Entry points and checks, all under \texttt{experiments/}.}
\label{tab:entry-points}
\small
\setlength{\tabcolsep}{5pt}
\begin{tabular}{>{\raggedright\arraybackslash}p{0.25\textwidth}>{\raggedright\arraybackslash}p{0.39\textwidth}>{\raggedright\arraybackslash}p{0.29\textwidth}}
\toprule
Result & Entry point & Check \\
\midrule
Visibility, lag, CWE, unknowns and reader check (\S\ref{sec:data}) & \texttt{affected\_\allowbreak history\_\allowbreak report}, \texttt{product\_\allowbreak lag}, \texttt{cwe\_\allowbreak availability}, \texttt{unknown\_\allowbreak shares}, \texttt{reader\_\allowbreak spot\_\allowbreak check} & \texttt{independent\_\allowbreak affected\_\allowbreak check} \\
Exploitation evidence (\S\ref{sec:data}) & \texttt{build\_\allowbreak evidence}, \texttt{kev\_\allowbreak prepublication\_\allowbreak evidence}, \texttt{kev\_\allowbreak prepublication\_\allowbreak report\_\allowbreak sources} & \texttt{independent\_\allowbreak evidence\_\allowbreak check} \\
Decision chain, $2\times2$ and sensitivities (\S\ref{sec:chain}) & \texttt{decision\_\allowbreak chain} & \texttt{independent\_\allowbreak decision\_\allowbreak chain\_\allowbreak check} \\
Terminal matcher (\S\ref{sec:chain-results}) & \texttt{decision\_\allowbreak chain\_\allowbreak terminal} & \texttt{independent\_\allowbreak decision\_\allowbreak chain\_\allowbreak check -{}-terminal} \\
Day-executable rankings, budget fixed in advance (\S\ref{sec:chain-executable}, \S\ref{sec:chain-sensitivity}) & \texttt{decision\_\allowbreak chain\_\allowbreak executable\_\allowbreak rankings} & \texttt{independent\_\allowbreak decision\_\allowbreak chain\_\allowbreak executable\_\allowbreak check} \\
Replay design comparison (\S\ref{sec:chain-design-conflict}) & \texttt{cvss\_\allowbreak two\_\allowbreak tier\_\allowbreak gate}, \texttt{cvss\_\allowbreak two\_\allowbreak tier\_\allowbreak diagnostics} & \texttt{vulrg\_\allowbreak verify}, \texttt{independent\_\allowbreak decision\_\allowbreak chain\_\allowbreak check} \\
Intervals and inventory families (\S\ref{sec:chain-sensitivity}) & \texttt{decision\_\allowbreak chain\_\allowbreak robustness}, \texttt{decision\_\allowbreak chain\_\allowbreak robustness\_\allowbreak report} & \texttt{independent\_\allowbreak decision\_\allowbreak chain\_\allowbreak robustness\_\allowbreak check} \\
Publication-day selection in the chain (\S\ref{sec:chain-llm}) & \texttt{chain\_\allowbreak llm\_\allowbreak kit}, \texttt{decision\_\allowbreak chain\_\allowbreak llm}, \texttt{decision\_\allowbreak chain\_\allowbreak llm\_\allowbreak pooled} & Per-inventory counts checked against archived replay outcomes \\
Product reference (\S\ref{sec:truth}) & \texttt{matching\_\allowbreak truth}, \texttt{matching\_\allowbreak truth\_\allowbreak replay} & \texttt{independent\_\allowbreak matching\_\allowbreak truth\_\allowbreak check} \\
KEV product audit (\S\ref{sec:truth-audit}) & \texttt{kev\_\allowbreak truth\_\allowbreak audit}, \texttt{kev\_\allowbreak truth\_\allowbreak audit\_\allowbreak model\_\allowbreak run}, \texttt{kev\_\allowbreak truth\_\allowbreak audit\_\allowbreak evidence}, \texttt{kev\_\allowbreak truth\_\allowbreak audit\_\allowbreak llm2\_\allowbreak run}, \texttt{kev\_\allowbreak truth\_\allowbreak audit\_\allowbreak score}, \texttt{kev\_\allowbreak truth\_\allowbreak audit\_\allowbreak adjudication}, \texttt{kev\_\allowbreak truth\_\allowbreak audit\_\allowbreak replay} & \texttt{kev\_\allowbreak truth\_\allowbreak audit\_\allowbreak model\_\allowbreak agreement}, \texttt{independent\_\allowbreak kev\_\allowbreak truth\_\allowbreak audit\_\allowbreak replay\_\allowbreak check} \\
Published evaluations (\S\ref{sec:published}) & \texttt{stage4\_\allowbreak reevaluation}, \texttt{stage4\_\allowbreak koscinski\_\allowbreak paired}, \texttt{vulrg\_\allowbreak replay} & \texttt{independent\_\allowbreak stage4\_\allowbreak check}, \texttt{vulrg\_\allowbreak verify} \\
Publication-day recovery (\S\ref{sec:recovery}) & \texttt{stage3\_\allowbreak paired\_\allowbreak evaluation}, \texttt{stage3\_\allowbreak strict\_\allowbreak post\_\allowbreak release} & \texttt{independent\_\allowbreak stage3\_\allowbreak model\_\allowbreak run\_\allowbreak check} \\
Candidate retrieval and misses (\S\ref{sec:recovery}) & \texttt{stage3\_\allowbreak retrieval}, \texttt{stage3\_\allowbreak paper\_\allowbreak decomposition} & \texttt{independent\_\allowbreak stage3\_\allowbreak retrieval\_\allowbreak check} \\
\midrule
\multicolumn{3}{l}{\emph{Exploratory analyses added after the results above were seen}} \\
EPSS around the listing day (\S\ref{sec:chain-scores}) & \texttt{epss\_\allowbreak listing\_\allowbreak event\_\allowbreak study}, \texttt{epss\_\allowbreak event\_\allowbreak figure} & Unit tests of the at-risk rule \\
Scorers, tie rules and listing-delay strata (\S\ref{sec:chain-design-conflict}) & \texttt{revision\_\allowbreak diagnostics}, \texttt{tie\_\allowbreak and\_\allowbreak scorer\_\allowbreak sensitivity} & Reproduces the archived newest-first arms exactly \\
Merged queue and mechanism (\S\ref{sec:chain-design-conflict}) & \texttt{replay\_\allowbreak design\_\allowbreak bridge}, \texttt{two\_\allowbreak tier\_\allowbreak mechanism} & Reproduces the archived schedules \\
Weekly EPSS percentile, admission accounting, model against first candidate, simulated dispersion (\S\ref{sec:chain-executable}, \S\ref{sec:chain-llm}, \S\ref{sec:recovery}, \S\ref{sec:published}) & \texttt{revision\_\allowbreak batch3}, \texttt{epss\_\allowbreak cohort}, \texttt{revision\_\allowbreak admission\_\allowbreak flow} & Reproduces the archived rankings exactly; counts checked against the replay's admission records \\
Overlap of covered pairs, split of the model's admissions, completion delay (\S\ref{sec:chain-executable}, \S\ref{sec:chain-llm}, \S\ref{sec:chain-sensitivity}) & \texttt{revision\_\allowbreak round4}, \texttt{revision\_\allowbreak round4\_\allowbreak admissions}, \texttt{revision\_\allowbreak round4\_\allowbreak delay}, \texttt{revision\_\allowbreak admission\_\allowbreak totals} & Reproduces the archived arms and all 37,566 archived indicators \\
CVE-level intervals (\S\ref{sec:chain-results}) & \texttt{cve\_\allowbreak level\_\allowbreak inference} & Reproduces the archived medians before resampling \\
Fixed product versions (Appendix~\ref{app:extra}) & \texttt{version\_\allowbreak filter\_\allowbreak check}, \texttt{version\_\allowbreak filter\_\allowbreak inputs} & Reproduces the archived outcomes of the 20 inventories \\
Dated public statements of exploitation and endpoint sensitivity (\S\ref{sec:chain-sensitivity}, Appendix~\ref{app:extra}) & \texttt{exploitation\_\allowbreak evidence\_\allowbreak dates\_\allowbreak run}, \texttt{exploitation\_\allowbreak evidence\_\allowbreak dates\_\allowbreak score}, \texttt{exploitation\_\allowbreak evidence\_\allowbreak dates\_\allowbreak pages}, \texttt{earliest\_\allowbreak evidence\_\allowbreak endpoint} & Refetch of 319 pages; human check of 60 CVEs; reproduces all 75,132 archived primary indicators \\
\bottomrule
\end{tabular}
\end{table*}

\paragraph{Fixed before results}
The retrospective briefs and prospective freeze record document which choices preceded each analysis. We recorded these decisions locally without external pre-registration.
The primary $2\times2$ decision chain and its budget (15\%, 30\%), matcher (NVD-only, recovery rules), ranking (CVSS-only, EPSS-only) and trusted-history sensitivities were fixed in \texttt{TASK\_decision\_chain.md} (23 November 2026) before any $2\times2$ replay outcome was computed.
Subsequent briefs were each written before their own runs, but were chosen after seeing the primary $2\times2$ results and are therefore exploratory relative to it: \texttt{TASK\_decision\_chain\_robustness.md} (24 November 2026, intervals and inventory families), \texttt{TASK\_decision\_chain\_executable\_rankings.md} (26 November 2026, day-executable rankings and pre-replay budget), \texttt{TASK\_cvss\_vs\_two\_tier\_gate.md} (30 November 2026, replay-design comparison in \S\ref{sec:chain-design-conflict}), and \texttt{TASK\_stage3\_retrieval.md} (23 November 2026, candidate-retrieval check).
For the model replay (\S\ref{sec:chain-llm}), \texttt{TASK\_decision\_chain\_llm.md} specified the paired median in advance and the pooled comparison was added after observing the ties.
For the KEV product audit, the units, sheets and annotation guide (\texttt{TASK\_kev\_truth\_audit.md}) were fixed before any annotation, and the answer key was withheld from the annotators and first compared with their sheets after all three had finished.
The prospective protocol (\texttt{docs/protocol.md}) and its analysis code were frozen locally on 22 November 2026 at 06:46 UTC (commit \texttt{69f3b3c}, protocol SHA-256 \texttt{a9dd915cf50f6ebf}, recorded in \texttt{docs/freeze-record.json}), before the first prospective enrolment day (23 November 2026; \S\ref{sec:prospective}).

\paragraph{Publication-day selections in the replay}
For Section~\ref{sec:chain-llm} we ran Qwen3.8-27B in BF16 and Qwen4-35B-A3B-FP8 in FP8.
Both used a 16,384-token context, greedy JSON decoding (temperature zero, seed 20261122), at most 2,000 output tokens and thinking disabled.
We issued eight requests at a time and repeated a fixed subset one request at a time.
Each model returned 79,665 replies for 79,667 new inputs.
The same two unusually long inputs yielded no reply from either model.
The remaining 8,414 inputs were byte-identical to records in the recovery study.
We reused the first model's replies to those records and obtained fresh replies from the second.
Of 88,079 replies per model, 87,478 passed the strict checks for the first model and 601 failed.
For the second, 87,508 passed, 568 failed and three were truncated.
Missing, invalid and truncated replies selected nothing.
Of 1,000 repeat replies per model, 996 and 994 passed, respectively.
The selected product sets agreed with the main run on 989 of 1,000 inputs for the first model and 948 of 1,000 for the second.

\begin{table}[!htb]
\centering
\caption{Coverage before KEV listing (\%) by inventory median and pooled across pairs. A is Qwen3.8 and B is Qwen4. Union adds the model to the dated rules. $\Delta$ is the paired pooled change from the rules in percentage points. Out is the percentage of spent tickets outside the product reference. Table~\ref{tab:chain-llm-30} gives the 30\% budget.}
\label{tab:chain-llm}
\footnotesize
\setlength{\tabcolsep}{4pt}
\begin{tabular}{@{}lrrcr@{}}
\toprule
Matcher & Med. & Pool & $\Delta$ [95\% interval] & Out \\
\midrule
\multicolumn{5}{@{}l}{\emph{Two-tier, 15\% budget}} \\
Rules & 9.80 & 11.23 & --- & 1.55 \\
Union A & 10.00 & 11.02 & $-0.21\;[-1.03,+0.51]$ & 4.17 \\
A alone & 6.67 & 8.24 & $-2.99\;[-8.23,+1.29]$ & 5.31 \\
Union B & 10.00 & 11.05 & $-0.18\;[-1.12,+0.61]$ & 4.27 \\
B alone & 9.20 & 9.84 & $-1.39\;[-5.48,+1.73]$ & 5.41 \\
\midrule
\multicolumn{5}{@{}l}{\emph{CVSS only, 15\% budget}} \\
Rules & 18.60 & 19.50 & --- & 1.83 \\
Union A & 20.00 & 20.36 & $+0.86\;[-0.65,+3.01]$ & 4.06 \\
A alone & 17.14 & 17.46 & $-2.04\;[-8.15,+3.69]$ & 5.29 \\
Union B & 20.00 & 20.33 & $+0.83\;[-0.69,+2.99]$ & 4.33 \\
B alone & 18.83 & 18.86 & $-0.64\;[-5.40,+3.97]$ & 5.57 \\
\bottomrule
\end{tabular}
\end{table}

\begin{table}[!htb]
\centering
\caption{Model selection in the decision chain at a 30\% budget; columns as in Table~\ref{tab:chain-llm}, with Lost/new giving the numbers of pairs that lose and gain a ticket before listing relative to the rules. A is Qwen3.8 and B is Qwen4.}
\label{tab:chain-llm-30}
\footnotesize
\setlength{\tabcolsep}{2.5pt}
\begin{tabular}{@{}lrrcrr@{}}
\toprule
Matcher & Med. & Pool & $\Delta$ [95\% interval] & Out & Lost/new \\
\midrule
\multicolumn{6}{@{}l}{\emph{Two-tier, 30\% budget}} \\
Rules & 16.36 & 17.89 & --- & 1.53 & --- \\
Union A & 17.45 & 18.85 & $+0.96\;[-0.70,+3.22]$ & 4.25 & 58/118 \\
A alone & 17.69 & 18.56 & $+0.67\;[-5.81,+6.43]$ & 6.16 & 370/412 \\
Union B & 17.80 & 18.72 & $+0.83\;[-0.94,+3.17]$ & 4.37 & 69/121 \\
B alone & 20.00 & 20.38 & $+2.49\;[-3.03,+7.40]$ & 6.49 & 263/419 \\
\midrule
\multicolumn{6}{@{}l}{\emph{CVSS only, 30\% budget}} \\
Rules & 28.57 & 28.61 & --- & 1.63 & --- \\
Union A & 30.84 & 30.60 & $+2.00\;[-0.11,+4.84]$ & 3.82 & 50/175 \\
A alone & 28.35 & 26.58 & $-2.03\;[-8.93,+4.19]$ & 5.57 & 541/414 \\
Union B & 30.77 & 30.62 & $+2.01\;[-0.06,+4.80]$ & 4.05 & 49/175 \\
B alone & 28.57 & 27.63 & $-0.97\;[-7.01,+4.46]$ & 5.76 & 464/403 \\
\bottomrule
\end{tabular}
\end{table}

\paragraph{Admission accounting for the model arms (exploratory)}
Both arms are offered 175,096 tickets; the rules use 99.5\% of them and the union 99.6\%.
Every pair the union newly covers (36 under Two-tier and 109 under CVSS) received its ticket on a day when the same inventory under the rules had used its whole allowance.
Across all cohort CVEs, exploited or not, the union moves 115,248 admissions earlier and adds 42,409 pairs that the rules never admit during the replay. The reference names other products for 32,366 of them and no verifiable product for the remaining 10,043, which therefore cannot be judged.
Their share of spent tickets includes false matches, products that NVD omits and matches that cannot be verified, so not all of it is wasted work.
Of the 342 added timely admissions, 32 receive a ticket before listing under Two-tier; four further pairs that the rules already admitted in time become covered, and 49 previously covered pairs lose their ticket, a net change of $-13$ pairs.
Under the CVSS ordering the corresponding numbers are 91, 18 and 55, a net change of $+54$.
Ranking or capacity misses rise from 2,828 to 3,183 under Two-tier and from 2,310 to 2,598 under CVSS.
At the 30\% budget the union's paired median change is still zero under both rankings (63 gains, 111 ties, 26 losses under Two-tier; 69, 113, 18 under CVSS), with 233 of the 342 extra timely matches under Two-tier and 207 under CVSS still lost to ranking or capacity.
The second model reduces matching misses to 2,370 and gives pooled shifts close to the first.
Adding Qwen3.8 shifts the gap between Two-tier and CVSS by $-1.07$ points [$-3.03$, $+0.35$] at 15\% and $-1.04$ [$-2.80$, $+0.36$] at 30\%.
Used alone, both models trail the rules at 15\% and under CVSS at 30\%, exceeding them only under Two-tier at 30\%.

\paragraph{KEV audit annotators}
LLM-1 is \nolinkurl{claude-opus-5-5}, called through the Anthropic Messages API with high effort, at most 64,000 output tokens, up to eight web searches and twelve page fetches per CVE, and a strict tool schema for the verdicts; the 175 CVEs cost an estimated US\$107.7.
LLM-2 is \nolinkurl{deepseek-v4-pro}, called through DeepSeek's Anthropic-compatible endpoint with thinking enabled, high effort and the same verdict tool, for an estimated US\$6.5.
Its evidence packets hold, per CVE, the text of every page LLM-1 fetched, deduplicated by URL; when the pages exceed 240,000 characters, each keeps its first 1,500 characters and 1,000 characters on either side of each mention of the CVE, vendor or product.
The first annotator used OpenAI \nolinkurl{gpt-6.1-sol} to assist search and reading.
Both model annotators received the annotation guide as their system prompt; manifests record its digest, the sheet digest and the request settings, and each CVE has a transcript of every request and the reply it received.

\section{Replay design diagnostics}\label{app:design}
All analyses in this appendix are exploratory: they were chosen after the per-inventory result of Section~\ref{sec:chain-design-conflict} was seen.

Across the 1,030 shared replay days (1 January 2024 to 26 October 2026), 82\% of inventory-days receive no ticket and the mean is 0.8 tickets per inventory per day.
The whole-catalogue replay issues a median of 20 tickets per day in the shared window and 13 per day across all 2,022 UTC days from 14 April 2021.

Two further choices were tested afterwards and are also exploratory.
The tie rule does not explain the reversal.
Every ordering breaks ties by newest publication; with ties broken by oldest publication, or at random over 20 seeds, CVSS still leads Two-tier in the per-inventory replay, by 4.5 and 6.9 pooled points, and still trails it in the whole-catalogue replay, by 11.1 and 6.6.
The scorer does matter.
An ordering by CVSS scores from sources other than NVD and CISA's ADP container leads Two-tier in both designs under every tie rule: by 5.3 to 6.9 pooled points per inventory, and by 4.0 to 4.5 points in the whole catalogue, where two of the three intervals reach zero.
This class is mostly the assigning CNA but also includes other ADP containers, such as supplier ADPs; the first tier of Two-tier still reads the highest score from any scorer.
There it covers 53.1\% of the addressable CVEs, against 44.0\% for the any-scorer ordering.
The reversal therefore belongs to the any-scorer ordering and not to CVSS as such.
Against EPSS alone, CVSS leads per inventory under every tie rule, by 6.2 to 10.0 pooled points.
Among CVEs listed within seven days of publication the lead falls to 0.8 points [$-0.2$, 2.0] with oldest-first ties, so we do not claim that CVSS beats EPSS for CVEs listed within seven days of publication.

Three exploratory diagnostics rule out simple causes of the per-inventory result.
Letting unused tickets carry over leaves CVSS ahead by a median of 7.7 points (95\% interval 2.4 to 12.5), in 173 inventories against 2.
Under expiry, tickets went unused because the queue was too short on only 0.14\% of inventory-days.
Removing Two-tier's three-day age limit, so that every CVE with CVSS $\geq 9.0$ has first-tier priority at any age, leaves CVSS ahead by 7.4 points (1.5 to 12.7).
The endpoint and its weighting do not reverse the sign either.
Counting each of the 167 KEV CVEs addressable in the sampled inventories once, CVSS leads by 8.4 points (3.5 to 13.6) under the per-inventory schedules.

The difference lies in how CVEs below CVSS 9.0 are ordered, where the CVSS rule uses CVSS and Two-tier uses early EPSS.
Under expiry, 550 inventory--CVE pairs are covered only by CVSS.
Of these, 189 were fixed within three days of publication and 361 later.
On the fix day, all 189 early fixes and 301 of the 361 later fixes had CVSS below 9.0.
The design changes the outcome through the queue.
Under the whole-catalogue schedules, the same 167 KEV CVEs leave CVSS behind by 4.2 points ($-9.8$ to $+1.1$).
Merging the 200 inventory queues into one, with the whole-catalogue budget rule applied to matcher admissions, still leaves CVSS ahead by 6.4 points (0.6 to 12.4).
The sign therefore changes between a queue of matched CVEs and a queue of every published CVE.
These two queues also differ in when a CVE is admitted and in what sizes the budget, and we have not separated those effects.

\section{Additional tables and figure}\label{app:extra}
\begin{figure}[!t]
\centering
\includegraphics[width=\columnwidth]{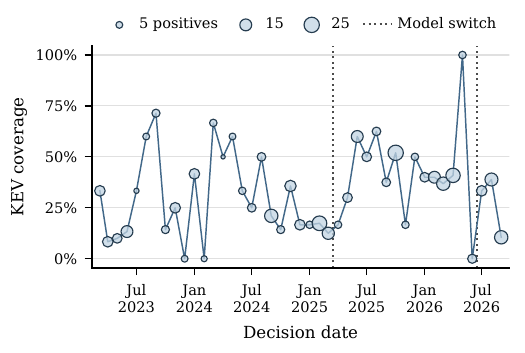}
\caption{Coverage of EPSS $\geq 0.088$ against KEV listings in the following 30 days on each of the 43 monthly decision dates. Marker area is proportional to the number of listed CVEs. Dotted lines mark the EPSS model updates of 17 March 2025 and 15 June 2026.}
\label{fig:epss-dates}
\end{figure}

Table~\ref{tab:chain-sensitivity} in \S\ref{sec:chain-sensitivity} reports the sensitivity of the $2\times2$ replay. Table~\ref{tab:delay} gives the completion-delay check. Table~\ref{tab:decomposition} divides the KEV CVEs of the recovery study by outcome and year. Table~\ref{tab:truth-audit-replay} gives the replay on the audited KEV product reference with its sensitivity rows, and Figure~\ref{fig:epss-dates} the single-date threshold recall for each of the 43 monthly decision dates.
For the pre-replay budget, each inventory receives a constant daily rate equal to 15\% of the 2023 CVEs affecting it as of 31 December 2023, a median of 106\% of primary tickets; the overstatement is 56.7 points [44.6, 68.8], and 9.7 [1.0, 17.5] under CVSS-only ranking.
Restricted to the 115 distinct KEV CVEs listed within 60 days of publication, it is 45.2 points [28.6, 60.0] under the primary budget and 53.3 [38.5, 68.8] under the pre-replay budget.
By publication year, the overstatement is 56.7 points for 2024, 54.2 for 2025, and 33.3 for 2026, whose cohort ends in August and has the shortest follow-up.

\begin{table}[!htb]
\centering
\caption{Completion delay (post-hoc, exploratory). Ticket selection days are those of the archived Two-tier replay at the 15\% budget; a pair counts as covered only if selection day plus delay falls before the KEV listing day. Median within-inventory differences in percentage points with 95\% intervals: total overstatement (oracle matcher and snapshot scores minus dated matcher and dated scores), the gain from final product fields under the same matcher with dated and with snapshot scores, and their interaction. The overstatement is positive in all 200 inventories at every delay. A pair listed fewer than that many days after publication stays in the denominator and cannot be covered, so longer delays lower every arm mechanically.}
\label{tab:delay}
\footnotesize
\setlength{\tabcolsep}{3pt}
\begin{tabular}{@{}rcrrc@{}}
\toprule
Days & Total & Dated & Snap. & Interaction \\
\midrule
0 & 52.4 [38.5, 63.9] & 3.1 & 21.8 & 19.0 [10.1, 27.9] \\
1 & 50.0 [35.7, 60.0] & 3.0 & 21.7 & 18.1 [8.7, 26.2] \\
3 & 47.6 [34.2, 57.6] & 2.4 & 19.2 & 17.0 [8.1, 25.0] \\
7 & 41.2 [27.1, 53.0] & 0.0 & 17.6 & 14.5 [6.7, 24.0] \\
14 & 37.0 [22.2, 48.7] & 0.0 & 16.5 & 14.4 [5.9, 22.8] \\
21 & 31.3 [17.4, 43.2] & 0.0 & 13.9 & 11.7 [3.3, 20.0] \\
\bottomrule
\end{tabular}
\end{table}

\paragraph{CWE visibility on the publication day}
NVD's CWE field, which carries the CNA's assignment as well as NVD's own, named a CWE on the publication day for 68.1\% of the KEV-listed CVEs of 2024 and 84.8\% of those of 2025.
We call an assignment specific when at least one identifier is allowed for mapping in the CWE catalogue (usage Allowed or Allowed-with-Review); classes the catalogue discourages or prohibits for mapping, such as CWE-20 or a category, are not.
Specific CWEs were visible on the publication day for 55.0\% and 72.1\%, and on the listing day for 73.1\% and 84.3\%.
On the publication day the CWE came from the CNA for 103 of the 109 2024 CVEs with one and 148 of the 167 of 2025; CISA's ADP container supplied 2 and 19, and NVD itself 4 and none.
The publication-day CWE was later changed for 16 of the 109 and 22 of the 167.
Across all CVEs published in 2025, not only exploited ones, a specific CWE was visible on the publication day for 71.2\%.

\paragraph{States that cannot be recovered}
Table~\ref{tab:unknown} gives, for each field, the share of CVEs whose publication-day state is unknown.
The CNA/ADP products of CVEs published in 2021 and 2022 are unknown because their records entered the CVE List repository by bulk import; the CVSS share for 2021 is CVEs published before the release window opens on 14 April 2021.
Among KEV-listed CVEs the NVD configuration share is higher, 10.7\% for 2025, probably because their records are edited more often and an unverifiable undo hides every earlier day.
These shares are lower bounds before 2024: from 2024 every CVE has NVD's receipt event, but in 2021 and 2022 none has it and in 2023 only 16\%, so a value present in the snapshot with no recorded addition is assumed to have been there at publication.

\begin{table}[!htb]
\centering
\caption{Share (\%) of CVEs whose state on the publication day is unknown, by field and publication year, all CVEs.}
\label{tab:unknown}
\small\setlength{\tabcolsep}{3pt}
\begin{tabular}{lrrrrrr}
\toprule
Year & CVEs & NVD conf. & CNA/ADP & CVSS & CWE & Descr. \\
\midrule
2021 & 20,195 & 4.1 & 100.0 & 26.3 & 0.3 & 0.0 \\
2022 & 25,244 & 3.7 & 100.0 & 0.5 & 0.3 & 0.0 \\
2023 & 29,101 & 2.6 & 22.7 & 0.2 & 0.1 & 0.1 \\
2024 & 40,309 & 3.7 & 0.0 & 0.0 & 0.0 & 0.1 \\
2025 & 48,448 & 2.3 & 0.0 & 0.0 & 0.0 & 0.0 \\
2026 & 87,569 & 0.5 & 0.0 & 0.1 & 0.2 & 0.0 \\
\bottomrule
\end{tabular}
\end{table}

\begin{table*}[!tp]
\centering
\caption{The oracle-based $2\times2$ replay on the audited KEV product reference, over the 200 sampled inventories. Effects and changes from the baseline ($\Delta$) are medians of within-inventory differences in percentage points, so the components need not sum to the total; $+/0/-$ counts inventories with a positive, zero and negative total.}
\label{tab:truth-audit-replay}
\begin{tabular}{llrrrrr}
\toprule
Ranking & Reference & $+/0/-$ & Total ($\Delta$) & Matching ($\Delta$) & Ranking ($\Delta$) & Interaction ($\Delta$) \\
\midrule
Two-tier & $T_{\mathrm{NVD}}$ & 200/0/0 & $+52.4$ & $+3.2$ & $+27.2$ & $+19.0$ \\
 & Audited & 200/0/0 & $+51.1$ ($-1.3$) & $+2.7$ ($-0.5$) & $+27.6$ ($+0.4$) & $+16.4$ ($-2.6$) \\
 & Removals only & 200/0/0 & $+51.2$ ($-1.2$) & $+2.6$ ($-0.5$) & $+28.6$ ($+1.4$) & $+16.4$ ($-2.6$) \\
 & Additions only & 200/0/0 & $+52.3$ ($-0.1$) & $+3.2$ ($0.0$) & $+26.9$ ($-0.3$) & $+18.9$ ($-0.1$) \\
 & IGEL Windows kept & 200/0/0 & $+52.1$ ($-0.3$) & $+2.4$ ($-0.8$) & $+26.6$ ($-0.6$) & $+20.0$ ($+1.0$) \\
 & WS2008 removed & 200/0/0 & $+51.1$ ($-1.3$) & $+2.9$ ($-0.3$) & $+28.3$ ($+1.2$) & $+16.4$ ($-2.6$) \\
\midrule
CVSS only & $T_{\mathrm{NVD}}$ & 162/19/19 & $+11.0$ & $+6.0$ & $0.0$ & $0.0$ \\
 & Audited & 160/21/19 & $+10.0$ ($-1.0$) & $+5.0$ ($-1.0$) & $0.0$ ($0.0$) & $0.0$ ($0.0$) \\
 & Removals only & 161/20/19 & $+10.0$ ($-1.0$) & $+5.0$ ($-1.0$) & $0.0$ ($0.0$) & $0.0$ ($0.0$) \\
 & Additions only & 161/20/19 & $+11.0$ ($0.0$) & $+6.0$ ($0.0$) & $0.0$ ($0.0$) & $0.0$ ($0.0$) \\
 & IGEL Windows kept & 161/19/20 & $+9.4$ ($-1.6$) & $+5.0$ ($-1.0$) & $0.0$ ($0.0$) & $0.0$ ($0.0$) \\
 & WS2008 removed & 160/21/19 & $+10.0$ ($-1.0$) & $+5.0$ ($-1.0$) & $0.0$ ($0.0$) & $0.0$ ($0.0$) \\
\bottomrule
\end{tabular}
\end{table*}

\paragraph{Improving the candidates of the recovery study}
Two changes to the candidate list (\S\ref{sec:recovery}) were chosen on 2023 non-KEV CVEs and frozen before any held-out number was computed.
One adds the CPE strings and package identifiers that CNA records began to carry; the other re-ranks the 400-candidate pool by the CNA vendor and product names.
On held-out CVEs, candidate recall at 20 rose from 77.8\% to 81.0\% (+3.2 [2.9, 3.5]), but for KEV CVEs of 2024--2026 by only 0.9 points (5 of 554), short of the 3 points required before rerunning the model.
Of those 554 candidate lists 153 changed, and one lost the product the model had correctly chosen.
Of the 84 KEV CVEs without a dictionary entry, MITRE assigned 20 and VulnCheck 7, against 5 among the 117 assigned by Microsoft.
On the publication day, 26.9\% of the 2024 and 2025 KEV CVEs had a CPE in the CNA record, and none had a package URL.

\paragraph{KEV product audit: tiers and verdicts}
The 658 audit units (\S\ref{sec:truth-audit}) fall into three tiers: units of the 116 CVEs whose coverage differs across the six primary Two-tier arms in at least one sampled inventory, units of the 51 other CVEs addressable in sampled inventories, and the remaining 47 units, which belong to named inventories or to admissions outside the reference (Table~\ref{tab:truth-audit-tiers}).
The roster is below the 800-unit limit set for sampling, so every unit is audited.
The first annotator labelled 626 units affected (95.1\%), 29 unaffected and 3 unclear.
This distribution describes the audit set rather than NVD or matcher error rates, as units are clustered by advisory (two Qualcomm CVEs alone account for 157).
Agreement between the first two annotators is $\kappa = 0.94$ inside the reference and $0.84$ outside.
We adjudicated their five disagreements under one rule (affected if the vendor confirms any version, unaffected only if a source excludes it, and unclear leaving the reference unchanged), resolving two as affected and three as unclear.
Most disagreements of the third annotator are unclear verdicts on downstream-repackaged products whose advisories were absent from the fetched pages.
Of the 29 unaffected verdicts, 28 come from two CVEs, and all 32 non-affected verdicts from four.
For CVE-2025-53521 (F5 BIG-IP Access Policy Manager), the vendor states that 13 other BIG-IP modules are unaffected in the versions it assessed.
The 16 removals are the 15 Windows products for CVE-2025-47827 and Fedora for CVE-2024-4577, which PHP Group limits to PHP-CGI on Windows; the 23 additions span 14 CVEs.
Additions alone move the Two-tier overstatement by 0.1 points.
Treating the IGEL revocation as affecting Windows, as a defender who must deploy it might, yields 52.1 points for Two-tier and 9.4 for CVSS (within the roughly one-point step resolution of CVSS medians), and dropping Windows Server 2008 for the unclear CVE-2024-26169 changes neither total (Table~\ref{tab:truth-audit-replay}).

\begin{table}[!htb]
\centering
\caption{KEV product-audit units and the adjudicated edits to $T_{\mathrm{NVD}}$, by tier. Fourteen tier-3 CVEs also have units in tier 1 or 2; the total counts each CVE once.}
\label{tab:truth-audit-tiers}
\footnotesize
\setlength{\tabcolsep}{1.5pt}
\begin{tabular}{lrrrrrr}
\toprule
Tier & CVEs & In $T_{\mathrm{NVD}}$ & Outside & Units & Added & Removed \\
\midrule
1.\ Arms differ & 116 & 365 & 19 & 384 & 4 & 13 \\
2.\ Other sampled & 51 & 221 & 6 & 227 & 6 & 0 \\
3.\ Remaining & 22 & 34 & 13 & 47 & 13 & 3 \\
\midrule
Total & 175 & 620 & 38 & 658 & 23 & 16 \\
\bottomrule
\end{tabular}
\end{table}

\paragraph{Fixed product versions (post-hoc, exploratory)}
The product reference ignores versions (\S\ref{sec:discussion}).
For the first 20 sampled inventories, in their stored order, we fixed each product at one version and kept a CVE only if a vulnerable NVD configuration for that product admits that version; the unfiltered run reproduces the archived outcomes of these inventories exactly.
A brief fixed the inventories, the version rule and the reported quantities before any number was computed.
With the highest version in the CPE dictionary at the end of 2023, 49.3\% of truly affected pairs and of offered tickets remain, and 60.2\% of the addressable KEV pairs (390 of 648).
The pooled Two-tier overstatement falls from 50.6 to 42.8 points and the median over the 20 inventories from 54.4 to 36.9, positive in 19; within inventory the median change is $-5.6$ points, the rest coming from smaller denominators.
Under the CVSS ordering the pooled overstatement rises from 8.2 to 12.8 points.
With the lowest version, 56.2\% of pairs remain and the pooled Two-tier overstatement is 46.6 points.
Of the 857 distinct products, 407 have no concrete version in the dictionary by that day and keep the unfiltered rule, so about half of the inventory slots are filtered; versions are ordered by one generic rule that may differ from a vendor's own precedence.

\paragraph{Dated public statements of exploitation (post-hoc, exploratory)}
The four non-KEV sources of \S\ref{sec:data} rarely date exploitation before the listing: for the 377 CVEs of 2024--2026 listed after publication (\S\ref{sec:chain-scores}), their earliest date equals the listing day for 295 and precedes it for 53.
After seeing this, we asked LLM-1, with the web tools and request settings of the KEV audit, for the earliest public, dated statement that attacks on each of these CVEs had been observed.
A brief fixed the units, the prompt, the reply schema and the scoring before any request.
The model saw the CVE identifier, publication date and description, with mentions of KEV and of scores removed, and not the listing date; it returned up to four candidates, each with a URL, one verbatim sentence and the date shown on the fetched page.
Proof-of-concept code, predictions, and pages that only relay the KEV listing do not count.
The earliest usable date precedes the listing for 268 CVEs (71.1\%), by a median of 5.5 days (interquartile range 2 to 20), falls on the listing day for 18 and after it for 33; 58 have none.
The 58 include 15 replies we rejected whole because a sentence or note exceeded the 300-character limit; truncating those fields instead gives 281, 18, 34 and 44.

Two checks bound what these counts mean.
Refetching the 319 pages, we retrieved 276, and 242 of them show both the recorded sentence and the recorded date.
One human checker then read a random 40 of the 268 pages dated before the listing, without the listing date.
For 27 (68\%; 95\% Wilson interval 52\% to 80\%) the page states exploitation of that CVE and the date is right; the date is right for 38.
Nine pages confirm attacks without tying them to this CVE among several, or say only that exploitation may have occurred, and three do not state it, one of them a vendor flag retracted the next day.
A vendor notice that an exploit ``exists in the wild'' was counted as a statement of exploitation.
For a random 20 of the 58 CVEs without a usable date, the checker found a dated statement for 11, eight of them before the listing; seven of the 11 were among the rejected replies.
The 268 therefore overstate confirmed statements, while the 58 overstate their absence, and with samples of 40 and 20 we do not combine the two into a corrected count.

The run used one model and one checker.
Posts on X could not be fetched, so a news page that relays one is dated later than the post, and the limits of eight searches and twelve fetches sometimes ran out before an earlier advisory was opened; both push dates later.
Page dates are those shown when the page was fetched, not archived copies.
The main replay uses KEV listing; Section~\ref{sec:chain-sensitivity} tests these dates as fixed-schedule endpoint sensitivity checks (\texttt{earliest\_evidence\_endpoint.py}). Starting from the archived ticket dates behind all 75,132 primary indicators across the 6,261 addressable pairs (167 CVEs), each check sets a CVE's cutoff to the earlier of its KEV listing date and its earliest dated evidence without changing daily admissions or budgets. Over the full cohort (6,261 pairs, 167 CVEs), pairs whose cutoff falls on or before publication day remain in the denominator with zero pre-cutoff coverage; the post-publication subsets drop pairs with cutoff on or before publication day, leaving 5,080 pairs (152 CVEs) under the four structured sources and 3,706 pairs (115 CVEs) under the web-search public statements.

\begin{table}[!htb]
\centering
\caption{Outcome of publication-day model selection for KEV CVEs, original candidates.}
\label{tab:decomposition}
\begin{tabular}{lrrrrr}
\toprule
Outcome & 2023 & 2024 & 2025 & 2026 & All \\
\midrule
Matched & 111 & 110 & 130 & 143 & 494 \\
No dictionary entry yet & 18 & 19 & 28 & 19 & 84 \\
Not among 20 candidates & 30 & 11 & 21 & 19 & 81 \\
Not selected by the model & 7 & 19 & 18 & 11 & 55 \\
No valid reply & 0 & 1 & 0 & 5 & 6 \\
\midrule
Total & 166 & 160 & 197 & 197 & 720 \\
\bottomrule
\end{tabular}
\end{table}

\end{document}